\documentclass[10pt,a4paper]{article}
\usepackage[T1]{fontenc}
\usepackage{lmodern}
\usepackage[margin=22mm,top=24mm,bottom=25mm,footskip=12mm]{geometry}
\usepackage{amsmath,amssymb,amsthm,bm}
\usepackage{graphicx,booktabs,caption}
\usepackage[authoryear,round]{natbib}
\usepackage{microtype}
\usepackage{placeins}
\usepackage{xcolor}
\definecolor{linkblue}{RGB}{24,68,103}
\usepackage[colorlinks=true,allcolors=linkblue,bookmarksnumbered=true]{hyperref}
\hypersetup{pdftitle={Higher-order aggregation of spatial medians for high-dimensional location testing},pdfauthor={Ping Zhao, Xiaoxu Zhang and Long Feng},pdfsubject={High-dimensional location testing},pdfkeywords={Spatial median, randomization, power sums, asymptotic independence}}

\protected\def\corremail{\href{mailto:xxzhang660@163.com}{xxzhang660@163.com}}
\newcommand{\E}{\mathrm E}
\newcommand{\Pp}{\mathrm P}
\newcommand{\R}{\mathbb R}
\newcommand{\N}{\mathcal N}
\newcommand{\OP}{O_{\mathrm P}}
\newcommand{\op}{o_{\mathrm P}}
\newcommand{\ind}{\mathbf 1}
\newcommand{\mat}[1]{\mathbf{#1}}
\newcommand{\dd}{\bm{\delta}}
\newcommand{\muu}{\bm{\mu}}
\newcommand{\zz}{\bm Z}
\newcommand{\wh}{\widehat}
\newcommand{\nn}[1]{\lVert #1\rVert}
\newcommand{\barF}{\overline\Phi}
\newcommand{\conv}{\xrightarrow{\mathrm d}}
\newcommand{\conp}{\xrightarrow{\mathrm P}}
\newcommand{\qset}{\mathcal Q}
\newcommand{\Aset}{\mathcal A}
\newcommand{\Ci}{\mathcal C}
\newcommand{\soo}{\bm s}
\DeclareMathOperator{\diag}{diag}
\DeclareMathOperator{\tr}{tr}
\DeclareMathOperator{\Var}{Var}
\DeclareMathOperator{\Cov}{Cov}
\DeclareMathOperator{\argmin}{arg\,min}
\newcommand{\prf}[1]{\begin{proof}[\normalfont\bfseries Proof of #1]}
\providecommand{\doi}[1]{\href{https://doi.org/#1}{\nolinkurl{#1}}}

\theoremstyle{plain}
\newtheorem{theorem}{Theorem}

\newtheorem{proposition}{Proposition}
\newtheorem{lemma}{Lemma}
\newtheorem{corollary}{Corollary}

\theoremstyle{definition}

\newtheorem{assumption}{Assumption}

\title{\bfseries\LARGE Higher-order aggregation of spatial medians\\
for high-dimensional location testing}
\author{Ping Zhao\textsuperscript{1}\qquad Xiaoxu Zhang\textsuperscript{2,*}\qquad Long Feng\textsuperscript{3}\\[7pt]
\small\textsuperscript{1}Tiangong University, Tianjin 300387, China\\
\small\textsuperscript{2}Changchun University of Technology, Changchun 130012, China\\
\small\textsuperscript{3}School of Statistics and Data Science, Nankai University, Tianjin 300071, China\\[3pt]
\small\textsuperscript{*}Corresponding author, \corremail}
\date{}
\begin{document}
\maketitle
\begin{abstract}
We propose a robust adaptive test for high-dimensional mean vectors under unknown signal sparsity and potentially heavy-tailed distributions. The proposed test combines the second, fourth and sixth power sums of a studentized spatial median with its largest squared coordinate. Under elliptical distributions, we establish the joint asymptotic distribution of these statistics and derive the power of the combined test under various alternatives. We show that incorporating higher-order power sums improves the detection of moderately sparse signals. A sign-flip procedure provides finite-sample size control under central symmetry. Simulation studies and two gene expression datasets demonstrate the effectiveness of the proposed method.

\medskip
{\raggedright\noindent\textit{Keywords.} Adaptive testing, asymptotic independence, Cauchy combination, randomization~test, spatial~median.\par}

\end{abstract}

\section{Introduction\label{sec:intro}}

Tests of high-dimensional mean vectors can detect a collective response even when changes in individual measurements are small. In a gene expression study, a treatment may affect several genes in the same pathway. With paired measurements, testing for an overall response amounts to testing whether the mean vector of the within-subject differences is zero. In the influenza vaccination studies analyzed here, the number of gene sets exceeds the number of participants in each cohort. When the dimension $p$ is at least the sample size $n$, the sample covariance matrix is singular and the classical test of \citet{hotelling1931} is undefined. The choice of a high-dimensional test depends on the sparsity of the mean shift and the tail behavior of the observations.

Quadratic statistics accumulate evidence from many small shifts and are therefore particularly effective against dense alternatives. In the two-sample problem, \citet{dempster1958,dempster1960} and \citet{bai1996} used Euclidean distances to avoid inverting the sample covariance matrix. \citet{chen2010} estimated the squared distance between the two means using cross-products of distinct observations, allowing unequal covariance matrices. For the one-sample problem, \citet{srivastava2008} standardized each coordinate by its sample standard deviation. Regularization \citep{chen2011} and random projection \citep{lopes2011} incorporate correlations into quadratic tests. \citet{huang2022} review high-dimensional mean tests.

Under sparse alternatives, noise from the many unaffected coordinates can obscure the signal in a quadratic statistic. In sparse Gaussian mixtures, higher criticism \citep{donoho2004} attains the detection boundary studied by \citet{ingster1997}. \citet{hall2010} extended higher criticism to correlated noise. For high-dimensional means, \citet{zhong2013} proposed thresholded sums that adapt to the unknown signal strength by maximizing over thresholds. In the two-sample setting, \citet{cai2014} used a maximum after a precision matrix transformation, and \citet{chen2019} combined transformation with thresholding.

Adaptive tests accommodate unknown sparsity by combining statistics sensitive to different alternatives. \citet{fan2015} augmented a baseline statistic with a screening component that detects large signals. For one- and two-sample mean tests, \citet{feng2024} established asymptotic independence of a sum and a maximum and based their decision on the smaller $p$-value.

Power sums also allow adaptation to intermediate degrees of sparsity. \citet{pan2014} developed adaptive sums of powered scores for genetic association studies, and \citet{xu2016} studied this approach for two-sample means. \citet{he2021} estimated sums of even powers by $U$-statistics that are asymptotically independent across distinct orders under the null. \citet{kock2023,kock2026} characterized the consistency of norm tests and showed that including intermediate norms can enlarge the set of detectable alternatives. In factor pricing models, \citet{zhao2026} and \citet{li2026} studied higher powers of individual pricing error statistics together with their maximum.

Heavy tails pose a separate problem because a single extreme observation can affect many sample means simultaneously. Robust $M$-estimation limits the influence of extreme values in individual coordinates \citep{huber1964,zhou2018}. Spatial methods use the direction of each observation relative to a center \citep{brown1983,mottonen1995,randles2000}. In high dimensions, \citet{wang2015} constructed a one-sample test from inner products of spatial signs. Subsequent work introduced invariance to coordinatewise rescaling \citep{feng2016}, developed two-sample tests \citep{fengzou2016} and incorporated radial information through inverse norm weights \citep{fenginv2021}. \citet{chak2017} showed that sign and rank tests can match the limiting power of mean-based tests under suitable mixing conditions and improve on it under stronger forms of dependence.

Under central symmetry, the center of the distribution is a spatial median and coincides with the mean whenever the latter exists. \citet{lixu2022} used the Euclidean distance between the sample and population spatial medians to develop location tests, and \citet{cheng2026} established Gaussian and bootstrap approximations for the sample spatial median over high-dimensional rectangles. \citet{giessing2023} proposed a self-normalized bootstrap test for elliptical data. To accommodate unknown sparsity under heavy tails, \citet{liuSS} combined a quadratic spatial-sign statistic with a maximum based on a scaled spatial median. Related combinations use marginal ranks \citep{zhangfeng2024} or inverse norm weights \citep{yan2025}.

The quadratic and maximum tests can both have low power against moderately sparse alternatives. The shifts may be too small for the maximum to detect and too few to outweigh the variability that unaffected coordinates contribute to the quadratic statistic. Higher powers give greater weight to the larger scores while still pooling information across coordinates. Under heavy tails, however, taking high powers of sample means can amplify the effect of extreme observations. \citet{zhang2025} address this problem with $U$-statistics formed from products of spatial signs across distinct observations.

We compute the second, fourth and sixth power sums and the largest squared coordinate of a single studentized spatial median. Before fitting the median, we standardize each coordinate using the pairwise-quantile residual (PQR) scale estimator of \citet{zhaoPQR}. Pairwise differences eliminate the unknown location, a property also used by \citet{fengwang2026} in two-sample testing. Inverse distances to the fitted median limit the influence of observations with large norms.

For local alternatives with equal standardized signal magnitudes and uniformly sampled signal locations, unequal marginal scales can reduce the power of spatial-sign power sums. At each order, our test matches the limiting power obtained by standardizing the observations with the true marginal scales before computing spatial signs. Products in which an observation occurs more than once can improve sensitivity to weak shifts and induce dependence among the power sums.

Under an elliptical model, we control the accumulated estimation error and obtain a joint Gaussian limit for any fixed collection of centered and normalized even power sums. This limit is independent of the Gumbel limit of the maximum under the null and a class of local alternatives. The radial distribution may have infinite moments of every positive order.

We combine the marginal $p$-values of the power sums and the maximum by the Cauchy method of \citet{liu2020}. To account for the dependence among the power sums, we use the same sign changes for all components and re-estimate the scales and spatial median for each signed sample. This calibration controls size in finite samples when the observations are independent and centrally symmetric about the hypothesized center.

The gain from including a higher power depends on the number and magnitude of the shifts. Consider local alternatives under which the maximum retains its null limit and the standardized drifts of the three power sums have finite limits. If the limiting drift of the fourth-order statistic strictly exceeds those of both the quadratic and sixth-order statistics, its inclusion increases the limiting power of the combined test at all sufficiently small fixed significance levels. For another class of moderately sparse alternatives, omitting the sixth-order statistic reduces the limiting power of the combined test from one to the nominal level.

In simulations with heavy-tailed observations, the four-component test has higher power than both mean-based competitors at every sparsity level considered. The gains from adding the fourth and sixth powers to the quadratic and maximum tests are largest under moderately sparse alternatives.

Section~\ref{sec:method} introduces the test and its calibration. Sections~\ref{sec:limit} and~\ref{sec:power} give the joint limiting distributions and the power comparisons. Sections~\ref{sec:sim} and~\ref{sec:blood} report the simulations and the analysis of paired gene expression data. Sections~\ref{sec:end} and~\ref{sec:proofs} contain the conclusions and the proofs, respectively.

Vectors are set in bold italics and matrices in bold upright type. Vector powers are taken coordinatewise. The subscripts $\mathrm{op}$ and $\mathrm{F}$ denote the spectral and Frobenius norms. We use $\top$ for transposition, $\tr$ for the trace and $\diag$ for a diagonal matrix with the specified entries. The standard normal distribution and survival functions are denoted by $\Phi$ and $\barF$. We write $\lesssim$ and $\asymp$ for one-sided and two-sided bounds up to positive constants. A generic constant $C$ may vary from line to line.

\section{Studentized spatial median and calibration\label{sec:method}}

Let $\bm X_1,\ldots,\bm X_n$ be independent $p$-dimensional observations with a common center $\bm\theta$. By subtracting the hypothesized center, we may write the testing problem as
\[
 H_0:\bm\theta=\bm 0 \qquad\text{against}\qquad H_1:\bm\theta\ne\bm 0 .
\]
In the intercept-only model, the residuals $e_{ij}=X_{ij}-\bar X_j$ satisfy $e_{ij}-e_{hj}=X_{ij}-X_{hj}$. The PQR scale estimator of \citet{zhaoPQR} thus depends on the observations only through their pairwise differences. With $N_2=\binom n2$ and $\tau_D=1/2$, define
\begin{equation}\label{eq:pqr}
 \wh H_j(t)=\frac{1}{N_2}\sum_{1\le i<h\le n}\ind_{\{|X_{ij}-X_{hj}|\le t\}},
 \qquad \wh q_j=\inf\{t\ge0:\wh H_j(t)\ge\tau_D\}.
\end{equation}
The order statistic $\wh q_j$ of rank $\lceil N_2\tau_D\rceil$ is a version of the Shamos scale \citep{park2022}. Trace normalization eliminates the common consistency factor and gives
\begin{equation}\label{eq:pqrD}
 \wh{\mat D}_Q=\frac{\diag(\wh q_1^2,\ldots,\wh q_p^2)}{p^{-1}\sum_{k=1}^p\wh q_k^2},
 \qquad \mat C=\wh{\mat D}_Q^{1/2}=\diag(c_1,\ldots,c_p).
\end{equation}
With $\bm Y_i=\mat C^{-1}\bm X_i$, the spatial median, its inverse-distance weights and the location estimator on the original scale are
\begin{equation}\label{eq:fit}
 \wh{\bm m}=\argmin_{\bm u\in\R^p}
       \sum_{i=1}^n \nn{\bm Y_i-\bm u}_2,\qquad
 w_i=\nn{\bm Y_i-\wh{\bm m}}_2^{-1},\qquad
 \wh{\bm\theta}=\mat C\wh{\bm m}.
\end{equation}
For a regular fit, the estimating equation $\sum_i w_i(\bm Y_i-\wh{\bm m})=\bm 0$ gives
\begin{equation}\label{eq:student}
 T_j=\frac{(\sum_i w_i)\wh\theta_j}{(\sum_i w_i^2X_{ij}^2)^{1/2}}
    =\frac{\sum_i w_i X_{ij}}{(\sum_i w_i^2X_{ij}^2)^{1/2}}.
\end{equation}
The scale estimates affect $T_j$ through the relative weights in~\eqref{eq:student}. We set all scores to zero if any $\wh q_j$ vanishes, if the spatial median is nonunique or if any fitted distance or denominator is zero. Under the conditions of Section~\ref{sec:limit}, these events have probability tending to zero.

Under $X_{ij}\mapsto\lambda_jX_{ij}$ with all $\lambda_j\ne0$, $\wh q_j$ becomes $|\lambda_j|\wh q_j$. Hence the standardized observations undergo coordinate reflections and a common dilation by $(\sum_j\lambda_j^2\wh q_j^2/\sum_j\wh q_j^2)^{1/2}$. The fitted median transforms in the same way and $T_j$ becomes $\mathrm{sign}(\lambda_j)T_j$. It follows that the statistics
\begin{equation}\label{eq:stat}
 S_q=\sum_{j=1}^p T_j^q,\quad q\in\qset,\qquad
 S_\infty=\max_{1\le j\le p}T_j^2
\end{equation}
are invariant to coordinatewise rescaling. Here $\qset$ is a fixed nonempty set of positive even integers. We denote the tests based on $S_q=\nn{\bm T}_q^q$ and $S_\infty=\nn{\bm T}_\infty^2$ by $L_q$ and $L_\infty$, respectively, where $\bm T=(T_1,\ldots,T_p)^\top$. We use $\qset=\{2,4,6\}$ in the numerical studies.

Let $\soo_0=\bm 1_n$. Independently of the observations, draw $\soo_1,\ldots,\soo_B$ independently and uniformly from $\{-1,1\}^n$. For each $b\in\{0,\ldots,B\}$, recompute~\eqref{eq:pqr}--\eqref{eq:student} from $(s_{bi}\bm X_i)_{i=1}^n$ and denote the statistics in~\eqref{eq:stat} by $S_{bq}$. In particular, the pairwise differences in~\eqref{eq:pqr} become $|s_{bi}X_{ij}-s_{bh}X_{hj}|$. For $q\in\Aset=\qset\cup\{\infty\}$, let $R_{bq}$ be the descending rank of $S_{bq}$ among $S_{0q},\ldots,S_{Bq}$. With $K=B+1$, define
\begin{equation}\label{eq:combo}
 U_{bq}=\frac{R_{bq}-1/2}{K},\qquad
 C_b=\sum_{q\in\Aset}\omega_q\cot(\pi U_{bq}),\qquad
 P_{\Aset}=\frac{\mathrm{rank}_{\downarrow}(C_0)}{K}.
\end{equation}
The weights $\omega_q$ are positive and sum to one. The last rank is taken among $C_0,\ldots,C_B$. At each ranking we break ties with a fresh set of independent uniform variables on $(0,1)$, independent of the data and signs. The half-rank offset keeps the cotangent finite. The combined test rejects when $P_{\Aset}\le\alpha$, and the marginal test uses the $p$-value $R_{0q}/K$. We use equal weights unless otherwise stated. The combination of the quadratic and maximum tests corresponds to $\Aset=\{2,\infty\}$.

\begin{proposition}\label{pr:exact}
Suppose the joint law of the sample is invariant under arbitrary row sign changes. For every $B\ge1$ and $0<\alpha<1$, the rejection probability of~\eqref{eq:combo} and of each marginal test equals $\lfloor K\alpha\rfloor/K$.
\end{proposition}

Independent observations that are centrally symmetric about zero satisfy the invariance condition of Proposition~\ref{pr:exact}. Re-estimating the PQR scales in each signed sample preserves exchangeability. Ranking the combined statistics accounts for the dependence among the marginal ranks induced by the common sign changes.

For a sign vector $\soo$ write $\mat C(\soo)$ for the recomputed scale matrix. With $\bm y_i=\mat C(\soo)^{-1}\bm X_i$, initialize $\bm m^{(0)}=\bm 0$ and solve~\eqref{eq:fit} by the Weiszfeld iteration
\[
 w_i^{(\ell)}=\nn{s_i\bm y_i-\bm m^{(\ell)}}_2^{-1},\qquad
 \bm m^{(\ell+1)}=\frac{\sum_i w_i^{(\ell)}s_i\bm y_i}{\sum_i w_i^{(\ell)}}.
\]
If an observation coincides with the origin, we check the subgradient condition there. We set the scores to zero if the origin is a spatial median and otherwise use the modified first step of \citet{vardi2001}. With direct enumeration of the pairs, linear-time selection of each median and $J$ iterations per fit, the cost for fixed $\qset$ is $O\{K(n^2p+Jnp+\ln K)\}$. All orders use the same fitted weights within a signed sample.

\section{Joint distribution of power sums and extremes\label{sec:limit}}

We derive the joint distribution under an elliptical model. Throughout this section, $n,p\to\infty$ and $L=\ln p$.

\begin{assumption}\label{as:model}
The observations are independent copies of
\begin{equation}\label{eq:model}
 \bm X=\bm\theta+\sqrt p\,\mat D\mat R^{1/2}\bm U/A,
\end{equation}
where $\mat D$ is positive diagonal, $\mat R=(\rho_{jk})$ is a correlation matrix and $\bm U$ is uniform on the unit sphere in $\R^p$, independent of $A>0$. For constants $c,C>0$,
\[
 \Pp(c\le A\le C)\ge 3/4,\qquad \E A^4\le C,\qquad
 n\Pp(A>C\sqrt L)\to0 .
\]
The law of $A$ may depend on $p$.
\end{assumption}

In~\eqref{eq:model}, $\bm\theta$ is the center of symmetry. If $\E(A^{-1})<\infty$, the coordinates of $\bm X$ are integrable and symmetry gives $\E\bm X=\bm\theta$. In this case $H_0$ is equivalent to $\E\bm X=\bm 0$.

The coordinates of $\mat D^{-1}(\bm X-\bm\theta)$ in~\eqref{eq:model} have a common marginal law. Under Assumptions~\ref{as:model} and~\ref{as:dep}, Lemma~\ref{lem:pqr} yields the uniform relative error bound
\[
 \max_{1\le j\le p}\left|\frac{(\wh{\mat D}_Q)_{jj}}{pD_{jj}^2/\tr(\mat D^2)}-1\right|
 =\OP(\sqrt{L/n}).
\]
The bound is uniform in the diagonal entries of $\mat D$, including sequences for which the ratio of the largest to the smallest entry diverges.

The moment and tail conditions on the inverse radius $A$ restrict the concentration of observations near the center while allowing heavy tails. For a normal scale mixture, write $\bm X-\bm\theta=\mat D\mat R^{1/2}\bm g/H$, where $\bm g\sim\N_p(\bm0,\mat I_p)$ and $H>0$ is independent of $\bm g$. Then $A=H\sqrt p/\nn{\bm g}_2$. The choices $H=1$ and $H=(\chi_\nu^2/\nu)^{1/2}$ give the normal and multivariate $t_\nu$ models, respectively. A finite mixture of centered normals with proportional scatter matrices corresponds to finitely many positive values of $H$. For these examples,
\[
 \E A^4=\E H^4\,\frac{p^2}{(p-2)(p-4)},\qquad
 \Pp(A>t)\le \Pp(H>t/2)+\Pp(\chi_p^2<p/4).
\]
The chi-square tail bounds and $n=O(p)$ imply the conditions on $A$ in Assumption~\ref{as:model}. For positive definite $\mat R$, the choice $A=1$ places all observations on a common ellipsoid.

\begin{assumption}\label{as:dep}
For constants $C<\infty$ and $\rho_*<1$,
\[
 n\le Cp,\qquad \frac{\sqrt p\,L}{n}\to0,\qquad
 \nn{\mat R}_{\rm op}\le C,\qquad \max_{j\ne k}|\rho_{jk}|\le\rho_* .
\]
For every even $d$ from $2$ to $\max\qset$, $\kappa_{d,p}=p^{-1}\sum_{j,k}\rho_{jk}^d\to\kappa_d$.
\end{assumption}

Assumption~\ref{as:dep} permits $p/n\to\infty$. For $\rho_{jk}=\rho^{|j-k|}$ with fixed $|\rho|<1$, summing by lags gives $\kappa_d=(1+\rho^d)/(1-\rho^d)$. More generally, $1\le\kappa_{d,p}\le\kappa_{2,p}\le\nn{\mat R}_{\rm op}$. The constants $\kappa_d$ determine the asymptotic variances, whereas the critical values in~\eqref{eq:combo} are computed from the sign flips.

Let $\beta_p=\E A$, $\muu=\mat D^{-1}\bm\theta$ and $\dd=\sqrt n\,\beta_p\muu$. We consider standardized shifts satisfying
\begin{equation}\label{eq:range}
 \nn{\dd}_2^2=O(\sqrt p),\qquad \nn{\dd}_\infty=O(\sqrt L).
\end{equation}
For a standard normal variable $Z$, put $m_q=\E Z^q$ and $m_0=1$. Define
\begin{align}
 Q_q&=p^{-1/2}(S_q-pm_q),\qquad M=S_\infty-b_p,\qquad b_p=2L-\ln L,\label{eq:cent}\\
 \Delta_q(\dd)&=\frac1{\sqrt p}\sum_{j=1}^p
       \{\E(Z+\delta_j)^q-m_q\}
   =\sum_{\substack{2\le d\le q\\ d\ {\rm even}}}
     a_{qd}\Psi_d,\quad
 a_{qd}=\binom qd m_{q-d},\quad \Psi_d=p^{-1/2}\sum_j\delta_j^d.\label{eq:drift}
\end{align}
We set $a_{qd}=0$ if $d>q$. Write $\bm Q=(Q_q)_{q\in\qset}$, $\bm{\Delta}(\dd)=(\Delta_q(\dd))_{q\in\qset}$ and define the matrix $\mat V$ and distribution function $F_\infty$ by
\begin{equation}\label{eq:V}
 V_{qr}=\sum_{\substack{2\le d\le\min(q,r)\\ d\ {\rm even}}}
           d!\,a_{qd}a_{rd}\kappa_d,\qquad
 F_\infty(x)=\exp\{-\pi^{-1/2}\exp(-x/2)\}.
\end{equation}
The rows of $(a_{qd})$ are linearly independent since $a_{qq}=1$. Hence $\mat V$ is positive definite.

\begin{theorem}\label{th:joint}
Under Assumptions~\ref{as:model} and~\ref{as:dep} and~\eqref{eq:range},
$\bm Q-\bm{\Delta}(\dd)\conv\bm W\sim\N(\bm0,\mat V)$. If, in addition,
\begin{equation}\label{eq:weak}
 \limsup_{p\to\infty}\frac{\nn{\dd}_\infty}{\sqrt{2L}}<1-1/\sqrt2,
\end{equation}
then
\[
  \big(\bm Q-\bm{\Delta}(\dd),M\big)\conv(\bm W,G),
  \qquad G\sim F_\infty,\qquad \bm W\ \text{and }G\ \text{are independent}.
\]
If instead $\liminf_{p\to\infty}\nn{\dd}_\infty/\sqrt{2L}>1$, then $M\conp+\infty$.
\end{theorem}

The joint convergence includes the null case $\dd=\bm0$ and alternatives with diverging drift in~\eqref{eq:drift}. Under~\eqref{eq:range}, at most $O(\sqrt p)$ coordinates can have shifts exceeding any fixed positive constant in absolute value. Condition~\eqref{eq:weak} ensures that these coordinates have a negligible effect on the limiting distribution of the maximum.

For $\qset=\{2,4,6\}$, the coefficient matrix $\mat H$ in~\eqref{eq:drift} and the covariance matrix in~\eqref{eq:V} take the form
\begin{equation}\label{eq:H}
 \mat H=\begin{pmatrix}1&0&0\\6&1&0\\45&15&1\end{pmatrix},\qquad
 \bm{\Delta}(\dd)=\mat H\begin{pmatrix}\Psi_2\\\Psi_4\\\Psi_6\end{pmatrix},\qquad
 \mat V=\mat H\diag(2\kappa_2,24\kappa_4,720\kappa_6)\mat H^\top .
\end{equation}
Even for $\mat R=\mat I_p$, the limiting correlation between $Q_2$ and $Q_4$ is $\sqrt{3}/2$. To identify the terms responsible for this dependence, consider the products with distinct observation indices in the expansion of $T_j^q$. Define
\[
 b_{ij}=\frac{w_iX_{ij}}{(\sum_h w_h^2X_{hj}^2)^{1/2}},\qquad
 E_q=\frac{q!}{\sqrt p}\sum_{j=1}^p
            \sum_{1\le i_1<\ldots<i_q\le n}\prod_{h=1}^q b_{i_hj}.
\]
On a regular fit, $\sum_i b_{ij}=T_j$ and $\sum_i b_{ij}^2=1$. On the exceptional events specified in Section~\ref{sec:method}, set $E_q=0$. Each product in $E_q$ depends on the full sample through the fitted weights and the column denominators. Define
\begin{equation}\label{eq:orth}
  O_2=Q_2,\qquad O_4=Q_4-6Q_2,\qquad
  O_6=Q_6-15Q_4+45Q_2 .
\end{equation}

\begin{proposition}\label{pr:orth}
Let Assumptions~\ref{as:model} and~\ref{as:dep} and~\eqref{eq:range} hold for $\qset=\{2,4,6\}$. Then
\[
 \max_{q\in\qset}|E_q-O_q|=\OP(\sqrt p\,L/n)=\op(1).
\]
The vector $(O_q-\Psi_q)_{q\in\qset}$ converges to independent centered normals with variances $q!\kappa_q$. Under~\eqref{eq:weak} these limits are jointly independent of the limiting maximum. The same limits hold with $E_q$ in place of $O_q$.
\end{proposition}

The repeated indices in $Q_4$ contribute the term $6Q_2$ to first order. For example, suppose that $s$ coordinates of $\dd$ have common absolute value $a$, the rest are zero, $s/\sqrt p\to\infty$ and $\eta_p=sa^2/\sqrt p\to\eta\in(0,\infty)$. The drift of $E_4$ is $\Psi_4=\eta_p a^2\to0$, whereas the drift of $Q_4$ is $6\eta_p+\Psi_4\to6\eta$. Under the null, the limiting marginal $p$-values of the three orthogonalized statistics and the maximum are independent uniforms. Their weighted Cauchy combination has a standard Cauchy distribution.

Let $(\bm Q^*,M^*)$ denote the statistics in~\eqref{eq:cent} computed from a new signed sample with its own PQR scales. Write $\Pp_*$ for probability over the sign vector conditional on the observations.

\begin{theorem}\label{th:rand}
Under Assumptions~\ref{as:model} and~\ref{as:dep} and~\eqref{eq:range},
\[
 \sup_{\bm t,x}
 \left|\Pp_*(\bm Q^*\le\bm t,M^*\le x)
       -\Pp(\bm W\le\bm t) F_\infty(x)\right|\conp0 ,
\]
where vector inequalities are componentwise. The same conclusion holds for the empirical distribution of the $B$ independent sign replicates when $B\to\infty$.
\end{theorem}

The sign-flip distribution converges to the joint null law throughout~\eqref{eq:range}, including alternatives for which the observed maximum diverges.

\section{Power and choice of order\label{sec:power}}

Let $\sigma_q=V_{qq}^{1/2}$, $\bm Z_0=(W_q/\sigma_q)_{q\in\qset}$ and let $U$ be uniform on $(0,1)$ independently of $\bm Z_0$. For a nonnegative vector $\bm h=(h_q)_{q\in\qset}$ define
\begin{equation}\label{eq:limitC}
 \Ci(\bm h)=\sum_{q\in\qset}\omega_q
     \cot\{\pi\barF(Z_{0q}+h_q)\}+\omega_\infty\cot(\pi U).
\end{equation}
Let $H_\omega$ be the distribution function of $\Ci(\bm0)$ and $c_{\omega,\alpha}=H_\omega^{-1}(1-\alpha)$. The independent Cauchy term in~\eqref{eq:limitC} gives $H_\omega$ a continuous positive density. For $\Aset=\{2,\infty\}$, stability of the Cauchy law implies that $H_\omega$ is standard Cauchy.

\begin{theorem}\label{th:power}
Suppose Assumptions~\ref{as:model} and~\ref{as:dep} and~\eqref{eq:range} hold, $B\to\infty$ and $0<\alpha<1$. For fixed positive weights summing to one, the empirical distribution of $C_1,\ldots,C_B$ converges uniformly in probability to $H_\omega$. Moreover,
\[
 1-H_\omega(t)\sim(\pi t)^{-1}\qquad(t\to\infty).
\]
If~\eqref{eq:weak} holds and $\Delta_q(\dd)/\sigma_q\to h_q<\infty$ for every $q\in\qset$, then
\[
 \Pp(P_{\Aset}\le\alpha)\to\Pp\{\Ci(\bm h)>c_{\omega,\alpha}\},\quad
 \Pp(R_{0q}/K\le\alpha)\to\barF(z_{1-\alpha}-h_q),\quad
 \Pp(R_{0\infty}/K\le\alpha)\to\alpha ,
\]
where $z_u=\Phi^{-1}(u)$. If any $\Delta_q(\dd)\to\infty$ or if $\liminf\nn{\dd}_\infty/\sqrt{2L}>1$, the combination and the corresponding marginal test are consistent.
\end{theorem}

At a fixed level $\alpha$, the critical value is the quantile of $H_\omega$ and depends on the covariance in~\eqref{eq:H} when several powers are combined. The upper-tail equivalence gives $c_{\omega,\alpha}\sim1/(\pi\alpha)$ as $\alpha\downarrow0$.

Consider $s$ nonzero standardized shifts of common absolute size $a$ and put $\eta_p=sa^2/\sqrt p$. The drift in~\eqref{eq:drift} depends on the shifts only through $s$ and $a$. For $\qset=\{2,4,6\}$ the three standardized drifts are
\begin{equation}\label{eq:ranking}
 \frac{\eta_p}{\sqrt{2\kappa_2}},\qquad
 \frac{\eta_p(6+a^2)}{\sqrt{72\kappa_2+24\kappa_4}},\qquad
 \frac{\eta_p(45+15a^2+a^4)}{\sqrt{4050\kappa_2+5400\kappa_4+720\kappa_6}} .
\end{equation}
For $\eta_p\to\eta\in(0,\infty)$ and $s/\sqrt p\to\infty$, we have $a\to0$ and the quadratic test has the highest limiting marginal power. At intermediate sparsity, the fourth standardized drift exceeds the second precisely when
\[
        a^2>\sqrt{36+12\kappa_4/\kappa_2}-6 .
\]
The threshold increases with $\kappa_4/\kappa_2$. For $\mat R=\mat I_p$, the successive crossings of the three drifts occur at $a_{24}$ and $a_{46}$ defined by
\[
 a_{24}^2=\sqrt{48}-6,\qquad
 \frac{45+15a_{46}^2+a_{46}^4}{6+a_{46}^2}=\sqrt{10170/96}.
\]
The ratio on the left equals $u+9-9/(6+u)$ at $u=a_{46}^2$ and increases in $u$. Thus $a_{24}\simeq0.963$ and $a_{46}\simeq1.539$. If $\eta_p\to\eta\in(0,\infty)$ and $a\to a_0\in(a_{24},a_{46})$, Theorem~\ref{th:power} gives strictly higher limiting marginal power for $L_4$ than for $L_2$ and $L_6$. If $\eta_p\to0$ and $a$ stays bounded, each limiting power equals $\alpha$.

We next compare $\Aset_+=\{2,4,6,\infty\}$ and $\Aset_-=\{2,6,\infty\}$. Let $\Pi_\pm(\alpha)$ be their respective limiting rejection probabilities in Theorem~\ref{th:power}, with each critical value chosen at level $\alpha$.

\begin{proposition}\label{pr:four}
Suppose Assumptions~\ref{as:model} and~\ref{as:dep} hold for $\qset=\{2,4,6\}$, \eqref{eq:range} and~\eqref{eq:weak} hold, $B\to\infty$ and $\Delta_q(\dd)/\sigma_q\to h_q<\infty$ for each $q\in\qset$. If $h_4>\max(h_2,h_6)$, then for any fixed positive weights summing to one within each combination,
\[
 \lim_{\alpha\downarrow0}
 \frac{\ln\{\Pi_+(\alpha)/\Pi_-(\alpha)\}}{\sqrt{2\ln(1/\alpha)}}
 =h_4-\max(h_2,h_6)>0.
\]
In particular, $\Pi_+(\alpha)>\Pi_-(\alpha)$ for all sufficiently small fixed levels.
\end{proposition}

Here $\alpha$ tends to zero after $n$ and $p$ tend to infinity. For $\mat R=\mat I_p$, the strict drift inequality holds if $\eta_p\to\eta\in(0,\infty)$ and $a\to a_0\in(a_{24},a_{46})$.

When the common amplitude grows with $p$, the sixth power can determine consistency. We adapt the intermediate alternatives of \citet{li2026} to the sign-flip test based on the spatial median. For related consistency comparisons in Gaussian sequences, see \citet{kock2023}.

\begin{corollary}\label{co:gain}
Let Assumptions~\ref{as:model} and~\ref{as:dep} hold for $\qset=\{2,4,6\}$. Suppose $B\to\infty$, $0<\alpha<1$, $s=\lfloor c_s\sqrt p/L^b\rfloor$ and $a=c_a L^r$, where $c_s,c_a>0$, $0<r<1/2$ and $b>2r$. Take any support of size $s$ with $|\delta_j|=a$ on the support and zero elsewhere. Then the limiting rejection probability of the order-$q$ marginal test is
\[
 \begin{cases}
 \alpha,& qr<b,\\
 \barF(z_{1-\alpha}-c_sc_a^q/\sigma_q),& qr=b,\\
 1,&qr>b .
 \end{cases}
\]
The maximum and the combination of the two endpoints have limiting power $\alpha$. The four-component test is consistent for $2r<b<6r$. When $4r<b<6r$, omitting just the sixth power reduces its limiting power to $\alpha$.
\end{corollary}

For example, $r=1/4$ and $b=5/4$ give vanishing quadratic and fourth-order drifts and a diverging sixth-order drift. A single strong shift can reverse the comparison. If $\delta_1=2\sqrt{2L}$ and the other shifts vanish, then $\Delta_q(\dd)=O(L^{q/2}/\sqrt p)$ for every fixed $q$, while the maximum test is consistent.

Consider the normal scale mixture in Section~\ref{sec:limit}. Suppose $H>0$ has a fixed distribution with $\E(H^{-2})<\infty$ and $A=H\sqrt p/\nn{\bm g}_2$ satisfies Assumption~\ref{as:model}. The shift of $\bar X_j$ in units of its population standard deviation is $\sqrt n\,\mu_j/\{\E(H^{-2})\}^{1/2}$. Under Assumption~\ref{as:dep} and~\eqref{eq:range}, Lemma~\ref{lem:reduce} with $\soo=\bm 1_n$ gives $\sqrt n\,\beta_p\mu_j$ as the drift in the Gaussian approximation to $T_j$. Since $\beta_p=(\E H)\sqrt{p/2}\,\Gamma((p-1)/2)/\Gamma(p/2)\to\E H$, the squared ratio of the drift multiplier for $T_j$ to that for the standardized sample mean satisfies
\[
 \beta_p^2\E(H^{-2})\longrightarrow(\E H)^2\E(H^{-2})\ge1 .
\]
By Jensen's inequality and the strict convexity of $x\mapsto x^{-2}$ on $(0,\infty)$, equality holds if and only if $H$ is constant almost surely.

We next compare tests of the same order based on the spatial median and on spatial signs. For $Y_{ij}^\circ=\sqrt p\,X_{ij}/\nn{\bm X_i}_2$ and $T_j^{\rm S}=n^{-1/2}\sum_iY_{ij}^\circ$, define
\[
 S_q^{\rm S}=\sum_j(T_j^{\rm S})^q,\qquad
 S_q^{\rm U}=\frac{q!}{n^{q/2}}\sum_{j=1}^p\sum_{i_1<\cdots<i_q}
                     \prod_{h=1}^q Y_{i_h,j}^{\circ}.
\]
The power sum $S_q^{\rm S}$ includes products with repeated sample indices. Omitting these products gives the spatial-sign $U$-statistic of \citet{zhang2025} up to a positive factor that leaves the sign-flip ranks unchanged.

\begin{theorem}\label{th:sign}
Let $I$ be uniform over subsets of size $s$ and set $\delta_j=a\epsilon_j\ind_{\{j\in I\}}$ with $\epsilon_j\in\{-1,1\}$. The support and signal signs are independent of the errors. Conditional on $I$ and the signal signs, suppose Assumption~\ref{as:model} holds. Let Assumption~\ref{as:dep} hold for $\qset=\{2,4,6\}$, with $\rho_{jk}=\rho^{|j-k|}$ for fixed $|\rho|<1$ and $D_{jj}=f((j-1)/(p-1))$ for a continuous positive function $f$ on $[0,1]$. Suppose $\eta_p=sa^2/\sqrt p\to\eta\in(0,\infty)$, $a\to a_0\in[0,\infty)$, $B\to\infty$ and $0<\alpha<1$.

For $q\in\qset$, let $h_q$ be the limiting drift in~\eqref{eq:ranking}. Averaged over the support and signal signs, the level-$\alpha$ sign-flip tests based on $S_q$, $S_q^{\rm S}$ and $S_q^{\rm U}$ have limiting power $\barF(z_{1-\alpha}-h)$ with respective standardized drifts
\[
 h_q,\qquad \lambda_q h_q,\qquad \lambda_q\frac{\eta a_0^{q-2}}{\sqrt{q!\kappa_q}},\qquad\text{where}\qquad
 \lambda_q=\frac{\int_0^1 f(t)^q\,dt}{\{\int_0^1 f(t)^{2q}\,dt\}^{1/2}}.
\]
Here $a_0^0=1$. If $f$ is nonconstant, $S_q$ has strictly higher limiting power than $S_q^{\rm S}$ at each order.
\end{theorem}

In the Gaussian approximation, $S_q^{\rm S}$ assigns weights proportional to $D_{jj}^q$. Under uniform sampling of the support, $\lambda_q$ is the ratio of the mean weight to its root mean square. Extending $\lambda_q$ to real $q>0$, we see that the relative drift loss $1-\lambda_q$ increases with $q$ for nonconstant $f$. Indeed, H\"older's inequality gives strict convexity of $\psi(u)=\ln\int_0^1 f(t)^u\,dt$. Thus $(\ln\lambda_q)'=\psi'(q)-\psi'(2q)<0$. For $f(t)=1+2t$, $\lambda_2,\lambda_4,\lambda_6$ are $0.881,0.732,0.631$, respectively. With equal scales, $\lambda_q=1$. Applying $S_q^{\rm S}$ to $\mat D^{-1}\bm X_i$ with known scales therefore gives the same limiting power as $S_q$.

Repeated indices contribute only a constant at order two, since $S_2^{\rm S}=S_2^{\rm U}+p$. For $q=4,6$, put $c_q=\lambda_q\sigma_q/\sqrt{q!\kappa_q}$. By~\eqref{eq:ranking}, $S_q$ has strictly higher limiting power than $S_q^{\rm U}$ precisely when
\[
 6>(c_4-1)a_0^2 \quad(q=4),\qquad
 45+15a_0^2>(c_6-1)a_0^4 \quad(q=6).
\]
For $f(t)=1+2t$ and $\rho=0.4$, the spatial median tests are more powerful below $a_0\simeq3.096$ at order four and $a_0\simeq3.463$ at order six. The inequalities reverse above these thresholds. When $a_0=0$, even with equal scales, $S_4$ and $S_6$ retain positive drifts while the corresponding $U$-tests have limiting power $\alpha$.

For $S_\infty^{\rm S}=\max_j(T_j^{\rm S})^2$, the largest scales determine the leading term of the critical value. Signals in coordinates with smaller scales can then escape detection.

\begin{corollary}\label{co:signmax}
Retain the model, uniform support and calibration of Theorem~\ref{th:sign} with $f(t)=1+2t$. Replace the conditions on $s$ and $a$ by fixed $s\ge1$ and $a=b\sqrt{2L}$ with $1<b<3$. Averaged over the support and signal signs, the limiting powers of the tests based on $S_\infty$ and $S_\infty^{\rm S}$ are, respectively,
\[
 1\qquad\text{and}\qquad 1-(1-\alpha)\left(\frac{3/b-1}{2}\right)^s .
\]
\end{corollary}

\section{Simulation study\label{sec:sim}}

We compare the spatial median tests $L_2$, $L_4$, $L_6$, $L_\infty$ and their equally weighted Cauchy combinations $L_{2,\infty}$ and $L_{2,4,6,\infty}$ with ZWS \citep{zhang2025}, HXWP \citep{he2021} and FJLL \citep[Section~3.1]{feng2024}. All nine tests use the same sign flips. For ZWS and HXWP, we rank the unstudentized second- and sixth-order $U$-statistics across the signed samples. For all three competitors, we retain the minimum-$p$ rule and replace the original asymptotic calibration by the sign-flip calibration of Section~\ref{sec:method}.

Let $\mathbf{S}=\mat D\mat R\mat D$ with $D_{jj}=1+2(j-1)/(p-1)$ and $\rho_{jk}=\rho^{|j-k|}$. We consider $\N_p(\bm\theta,\mathbf{S})$, the multivariate $t_3$ distribution with location $\bm\theta$ and scatter $\mathbf{S}$, and the normal mixture
\[
  0.9\,\N_p(\bm\theta,\mathbf{S})+0.1\,\N_p(\bm\theta,9\mathbf{S}).
\]
We use $2{,}000$ replications per setting, $B=199$ sign vectors per replication and a nominal level of $5\%$.

To estimate size, we set $\bm\theta=\bm0$ and consider $(n,p)\in\{(40,120),(60,300),(80,600)\}$ with $\rho\in\{0.4,0.7\}$. To estimate power, we take $(n,p)=(60,300)$ and $\rho=0.4$. We select a subset $I$ of size $s$ uniformly at random and draw independent symmetric random signs $\epsilon_j$, independently of the errors. Set
\[
 \theta_j=D_{jj}\epsilon_j\sqrt{\frac{2.5\sqrt p}{ns}}\,\ind_{\{j\in I\}},\qquad
 s\in\{1,2,3,4,6,9,12,24,40,60,120,300\}.
\]
As $s$ increases, the standardized signal strength $n\nn{\mat D^{-1}\bm\theta}_2^2/\sqrt p$ remains constant and the amplitude in~\eqref{eq:ranking} decreases as $a=\beta_p(2.5\sqrt p/s)^{1/2}$.

\begin{table}[!htbp]
\caption{Empirical sizes (\%) of the nine sign-flip tests at the 5\% level, based on 2,000 replications per setting.}\label{tab:size}
\centering
\small\setlength{\tabcolsep}{2.5pt}\renewcommand{\arraystretch}{1.03}
\begin{tabular*}{\linewidth}{@{\extracolsep{\fill}}lclccccccccc@{}}
\toprule
&&&\multicolumn{4}{c}{Individual tests}&\multicolumn{5}{c}{Adaptive tests}\\
\cmidrule(lr){4-7}\cmidrule(lr){8-12}
$(n,p)$&$\rho$&Distribution&$L_2$&$L_4$&$L_6$&$L_\infty$&$L_{2,\infty}$&$L_{2,4,6,\infty}$&ZWS&HXWP&FJLL\\
\midrule
$(40,120)$ & 0.4 & Gaussian & 5.45 & 4.70 & 4.95 & 5.15 & 5.50 & 5.00 & 4.85 & 4.90 & 5.05 \\
 &  & $t_3$ & 5.45 & 5.15 & 5.25 & 5.30 & 4.90 & 4.95 & 4.75 & 5.30 & 4.70 \\
 &  & Normal mixture & 4.60 & 5.10 & 5.45 & 5.70 & 5.15 & 5.40 & 4.30 & 4.85 & 4.90 \\
\addlinespace[2pt]
$(40,120)$ & 0.7 & Gaussian & 6.85 & 6.55 & 6.20 & 5.45 & 6.25 & 6.40 & 6.15 & 6.30 & 6.30 \\
 &  & $t_3$ & 4.30 & 4.10 & 4.50 & 4.55 & 4.60 & 4.80 & 4.15 & 4.15 & 4.55 \\
 &  & Normal mixture & 4.50 & 4.80 & 4.85 & 4.85 & 4.90 & 5.15 & 4.55 & 4.75 & 4.90 \\
\addlinespace[2pt]
$(60,300)$ & 0.4 & Gaussian & 4.70 & 5.10 & 4.90 & 5.05 & 4.90 & 4.90 & 4.85 & 5.05 & 5.40 \\
 &  & $t_3$ & 4.70 & 4.40 & 4.75 & 4.35 & 4.75 & 5.00 & 4.60 & 4.35 & 4.55 \\
 &  & Normal mixture & 4.50 & 5.30 & 5.20 & 5.80 & 5.35 & 5.60 & 5.20 & 4.50 & 5.65 \\
\addlinespace[2pt]
$(60,300)$ & 0.7 & Gaussian & 4.80 & 4.65 & 5.10 & 5.15 & 4.95 & 4.80 & 5.10 & 5.15 & 4.50 \\
 &  & $t_3$ & 4.90 & 5.05 & 5.40 & 5.55 & 5.70 & 5.60 & 4.90 & 4.95 & 4.90 \\
 &  & Normal mixture & 5.10 & 4.95 & 5.05 & 4.45 & 5.20 & 5.20 & 5.25 & 4.80 & 5.25 \\
\addlinespace[2pt]
$(80,600)$ & 0.4 & Gaussian & 4.40 & 4.25 & 4.55 & 4.75 & 4.20 & 4.15 & 4.50 & 4.40 & 4.20 \\
 &  & $t_3$ & 5.55 & 5.20 & 5.10 & 5.20 & 5.35 & 5.10 & 5.55 & 4.90 & 4.60 \\
 &  & Normal mixture & 5.85 & 5.35 & 5.10 & 5.20 & 5.20 & 5.05 & 4.80 & 4.45 & 4.95 \\
\addlinespace[2pt]
$(80,600)$ & 0.7 & Gaussian & 5.45 & 5.10 & 4.85 & 4.95 & 4.95 & 5.20 & 4.80 & 5.20 & 5.00 \\
 &  & $t_3$ & 4.30 & 4.55 & 4.65 & 4.95 & 5.05 & 4.75 & 4.45 & 4.75 & 5.30 \\
 &  & Normal mixture & 5.05 & 4.90 & 4.75 & 4.45 & 4.45 & 4.55 & 4.25 & 5.25 & 4.90 \\
\bottomrule
\end{tabular*}
\end{table}

The empirical sizes of the nine sign-flip tests are close to the nominal level across the three distributions (Table~\ref{tab:size}). On the same null samples, the original asymptotic calibration of FJLL led to overrejection in every Gaussian setting and tended to be conservative under the $t_3$ distribution and the normal mixture.

\begin{figure}[!htbp]
\centering
\includegraphics[width=\linewidth]{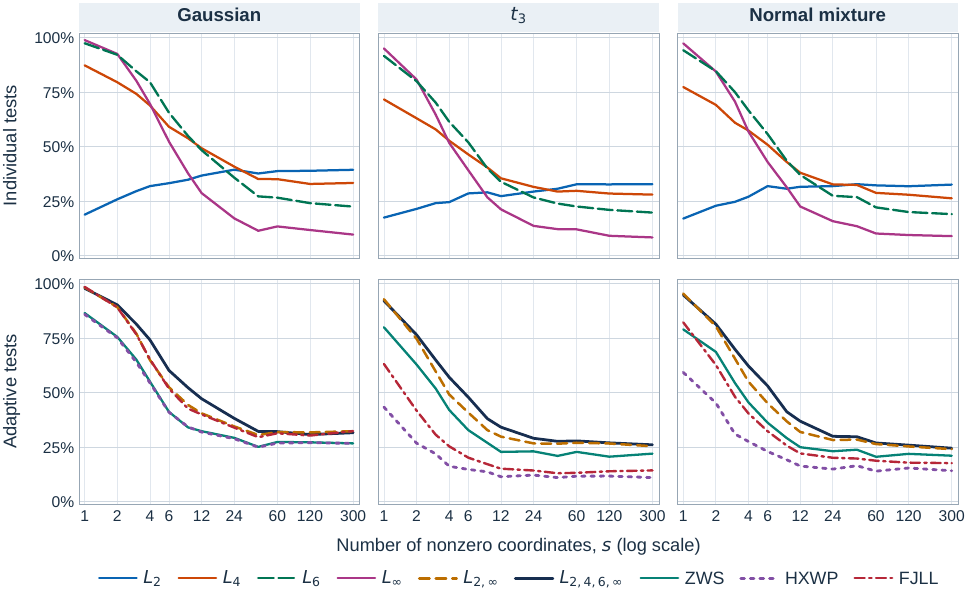}
\caption{Empirical power at the 5\% level as a function of the number of nonzero shifts for $n=60$, $p=300$ and $\rho=0.4$. The upper panels compare the four spatial median tests and the lower panels compare the five adaptive tests.}\label{fig:power}
\end{figure}

In the upper panels of Fig.~\ref{fig:power}, the maximum test has the highest power for a single nonzero shift. As the number of nonzero coordinates increases, the most powerful test changes successively to $L_6$, $L_4$ and $L_2$. The lower panels show the largest gains of $L_{2,4,6,\infty}$ over $L_{2,\infty}$ at intermediate sparsity, where neither the maximum nor the quadratic test has high power. The two combinations perform similarly at the sparsest and densest alternatives.

Under normality, FJLL and $L_{2,\infty}$ have similar power, as do ZWS and HXWP. Under the $t_3$ distribution and the normal mixture, $L_{2,4,6,\infty}$ has higher power than the two mean-based tests, HXWP and FJLL, at every support size considered. The gains are particularly pronounced under the $t_3$ distribution.
\FloatBarrier
\section{Real data analysis\label{sec:blood}}

We analyze whole-blood gene expression before and 14 days after influenza vaccination in two cohorts studied by \citet{franco2013}. In GSE48023, 110 women contributed 417 profiles in 2009--2010. Matching the 107 baseline and 98 day-14 profiles by participant yielded 95 pairs. In GSE48018, 116 men contributed 431 profiles in 2008--2009. The 111 baseline and 109 day-14 profiles yielded 105 pairs. We analyze the cohorts separately because they differ in season, sex and microarray platform.

We use normalized expression values from the Illumina HumanHT-12 v4 array for GSE48023 and v3 for GSE48018. We average probes within genes and then genes within each of the 346 gene sets in the BTM 2013 collection \citep{li2014}. These comprise 334 blood transcription modules and 12 cell-surface signatures, covering 2,771 measured genes in GSE48023 and 2,746 in GSE48018.

Let $\bm Y_{it}$ denote the gene set scores for participant $i$ on day $t$. We test whether $\bm X_i=\bm Y_{i,14}-\bm Y_{i,0}\in\R^{346}$ is centered at zero. Under the null, we assume independent, centrally symmetric differences and apply one sign per participant. We selected the cohorts and day~14 by comparing rejection frequencies across datasets and follow-up times. The $p$-values in Table~\ref{tab:full} are unadjusted for this selection. Table~\ref{tab:sub} compares the tests on subsets of the same selected data.

\begin{table}[!htbp]
\caption{Unadjusted $p$-values for the day-14 change from baseline based on 49,999 sign flips per cohort.}\label{tab:full}
\centering
\small\setlength{\tabcolsep}{1.25pt}\renewcommand{\arraystretch}{1.19}
\begin{tabular*}{\linewidth}{@{\extracolsep{\fill}}lrccccccccc@{}}
\toprule
&&\multicolumn{4}{c}{Individual tests}&\multicolumn{5}{c}{Adaptive tests}\\
\cmidrule(lr){3-6}\cmidrule(lr){7-11}
Cohort & $n$ & $L_2$ & $L_4$ & $L_6$ & $L_\infty$ & $L_{2,\infty}$ & $L_{2,4,6,\infty}$ & ZWS & HXWP & FJLL \\
\midrule
GSE48023 & 95 & 0.00032 & 0.00028 & 0.00026 & 0.00040 & 0.00032 & 0.00030 & 0.00044 & 0.00040 & 0.00046 \\
GSE48018 & 105 & 0.00002 & 0.00002 & 0.00002 & 0.00002 & 0.00002 & 0.00002 & 0.00002 & 0.00002 & 0.00002 \\
\bottomrule
\end{tabular*}
\end{table}

All nine tests reject in both cohorts at the 5\% level and attain the smallest possible $p$-value in GSE48018. For each cohort we draw 10,000 independent random permutations of the participants. We take the first $n$ participants in each permutation for $n\in\{20,25,30,35,40,45,50\}$ and use 199 common sign flips per subset.

\begin{table}[!htbp]
\caption{Rejection frequencies (\%) at the 5\% level over 10,000 subsets per size. All row maxima appear in italics.}\label{tab:sub}
\centering
\small\setlength{\tabcolsep}{1.25pt}\renewcommand{\arraystretch}{1.19}
\begin{tabular*}{\linewidth}{@{\extracolsep{\fill}}lrccccccccc@{}}
\toprule
&&\multicolumn{4}{c}{Individual tests}&\multicolumn{5}{c}{Adaptive tests}\\
\cmidrule(lr){3-6}\cmidrule(lr){7-11}
Cohort & $n$ & $L_2$ & $L_4$ & $L_6$ & $L_\infty$ & $L_{2,\infty}$ & $L_{2,4,6,\infty}$ & ZWS & HXWP & FJLL \\
\midrule
GSE48023 & 20 & 35.12 & 35.17 & \textit{35.21} & 30.19 & 34.55 & 35.16 & 23.55 & 22.11 & 30.71 \\
 & 25 & 44.47 & 44.69 & \textit{44.99} & 39.17 & 43.41 & 44.72 & 29.37 & 28.91 & 39.99 \\
 & 30 & 54.77 & 55.04 & \textit{55.46} & 49.14 & 54.07 & 55.12 & 35.71 & 35.87 & 49.78 \\
 & 35 & 63.63 & 64.29 & \textit{65.05} & 58.76 & 63.77 & 64.81 & 42.92 & 43.90 & 59.99 \\
 & 40 & 72.15 & 72.68 & \textit{73.60} & 68.11 & 72.30 & 73.13 & 49.89 & 52.26 & 68.97 \\
 & 45 & 80.26 & 81.05 & \textit{82.00} & 76.56 & 80.09 & 81.26 & 57.70 & 61.23 & 77.34 \\
 & 50 & 86.98 & 87.52 & \textit{88.50} & 83.50 & 86.93 & 87.83 & 65.60 & 69.46 & 84.54 \\
\midrule
GSE48018 & 20 & 73.61 & 77.79 & \textit{78.98} & 64.88 & 73.39 & 77.49 & 54.98 & 32.89 & 66.39 \\
 & 25 & 86.90 & 89.98 & \textit{90.67} & 81.56 & 87.04 & 89.65 & 69.83 & 42.08 & 81.19 \\
 & 30 & 94.59 & 96.28 & \textit{96.74} & 91.87 & 94.80 & 96.33 & 81.93 & 52.28 & 90.99 \\
 & 35 & 98.13 & 98.99 & \textit{99.18} & 96.97 & 98.36 & 98.86 & 90.47 & 61.43 & 96.65 \\
 & 40 & 99.49 & 99.80 & \textit{99.89} & 99.10 & 99.60 & 99.77 & 96.00 & 71.37 & 99.07 \\
 & 45 & 99.93 & 99.96 & \textit{99.98} & 99.85 & 99.93 & 99.96 & 98.72 & 79.01 & 99.80 \\
 & 50 & 99.99 & \textit{100.00} & \textit{100.00} & 99.97 & 99.98 & \textit{100.00} & 99.52 & 86.39 & 99.97 \\
\bottomrule
\end{tabular*}
\end{table}

\begin{samepage}
In Table~\ref{tab:sub}, $L_6$ has the highest rejection frequency in both cohorts, with a three-way tie at $n=50$ in GSE48018. Among the five adaptive tests, $L_{2,4,6,\infty}$ ranks first at every subset size. Its gain over $L_{2,\infty}$ persists across subset sizes in GSE48023. In GSE48018 the gain is largest in small subsets and narrows as both rejection frequencies approach one.
\par\end{samepage}
\clearpage
\section{Conclusions\label{sec:end}}

We develop a spatial median-based test for high-dimensional means under unknown signal sparsity. Our power analysis shows that incorporating the fourth and sixth powers can substantially improve the detection of moderately sparse alternatives.

The joint limit assumes a bounded spectral norm of the correlation matrix and fixed orders. Large eigenvalues may change the relative contributions of the Hermite terms. If the orders increase with dimension, the power sums and the maximum may depend on the same extreme coordinates. The results of \citet{kock2023} and \citet{zhang2025} suggest studying how these two features affect the joint limit.

\section{Technical details\label{sec:proofs}}
\subsection{Ranks, PQR scales and fitted distances}\label{sec:fit}

\prf{Proposition~\ref{pr:exact}}
Under the invariance assumption, the observed sample is uniform on its orbit under row sign changes. Conditional on the orbit, the observed sample and its independently randomized copies are i.i.d. by the argument following (4) in the proof of Theorem~2 of \citet{hemerik2018}. Applying the same scale and location estimators to each sample preserves exchangeability. Both rankings with independent tie breakers and the combination in~\eqref{eq:combo} commute with permutations of the $K$ samples. The observed marginal ranks and the final rank are therefore each uniform on $\{1,\ldots,K\}$, giving rejection probability $\lfloor K\alpha\rfloor/K$.
\end{proof}

Fix $\soo$ and write $\bar s=n^{-1}\sum_i s_i$. The constants in the following probability bounds are independent of $\soo$. Conditioning on the signs therefore extends the bounds to random signs independent of the observations.

Let $\wh q_j(\soo)$ and $c_j(\soo)$ denote the quantities in~\eqref{eq:pqr} and~\eqref{eq:pqrD} for the signed observations. Write $r_D=(p^{-1}\sum_jD_{jj}^2)^{1/2}$ and let $t_p$ be the median of $|W-W'|$ for independent copies $W,W'$ of $\sqrt p\,U_1/A$.

\begin{lemma}\label{lem:pqr}
Under Assumptions~\ref{as:model} and~\ref{as:dep}, $t_p\asymp1$. For any deterministic $\soo$ and all sufficiently small $u>0$,
\begin{equation}\label{eq:pqrtail}
 \Pp\left\{\max_j\left|\frac{\wh q_j(\soo)}{D_{jj}}-t_p\right|
 >u+2\|\muu\|_\infty\right\}\le 2p\exp(-c_0nu^2).
\end{equation}
When $\soo=\bm 1_n$,~\eqref{eq:pqrtail} holds with $u$ alone as the threshold. Under~\eqref{eq:range},
\[
 \max_j\left|\frac{r_D c_j(\soo)}{D_{jj}}-1\right|=\OP(\sqrt{L/n}).
\]
For $\soo=\bm 1_n$ this rate holds for arbitrary locations.
\end{lemma}

\prf{Lemma~\ref{lem:pqr}}
For large $p$, the density $f_p$ of $\sqrt p\,U_1$ has a uniform upper bound on $\R$ and a positive uniform lower bound on each fixed compact interval \citep[proof of Lemma~A.2, p.~30]{zhaoPQR}. The density $g_p(x)=\E\{A f_p(Ax)\}$ of $W$ inherits both bounds from $\E A\le C$ and $\Pp(c\le A\le C)\ge3/4$. For $H_p(t)=\Pp(|W-W'|\le t)$ and $t>0$,
\[
 H_p'(t)=2\int_{\R} g_p(x)g_p(x+t)\,dx,\qquad
 H_p(2M)\ge\Pp(|W|\le M)^2\ge\{3/4-1/(c^2M^2)\}^2
\]
for large $M$, since $\E(pU_1^2)=1$. The last bound exceeds $1/2$ for some fixed $M$. The derivative is bounded above by $2\sup_x g_p(x)$ and bounded below on $(0,2M+1]$ by restricting the integral to $[-1,1]$. Hence $t_p\asymp1$ and $|H_p(t_p\pm u)-1/2|\ge c_1 u$ uniformly for small $u>0$.

For the $j$th coordinate vector $\bm e_j$, we have $\nn{\bm e_j^\top\mat R^{1/2}}_2^2=\rho_{jj}=1$ even if $\mat R$ is singular. Thus $\bm e_j^\top\mat R^{1/2}\bm U\stackrel{\mathrm d}{=}U_1$ by spherical symmetry \citep[proof of Lemma~A.9]{fengwang2026}. For fixed $j$, the variables $W_{ij}=s_i(X_{ij}-\theta_j)/D_{jj}$ are therefore independent copies of $W$. Let $\widetilde H_j$ and $\tilde q_j$ denote the empirical distribution and median of the absolute pairwise differences of the $W_{ij}$. Replacing one row changes $\widetilde H_j(t)$ by at most $2/n$, and $\E\widetilde H_j(t)=H_p(t)$. Applying the bounded differences inequality \citep[Theorem~6.2]{blm2013} at $t_p\pm u$ and taking a union bound yields
\[
 \Pp\{\max_j|\tilde q_j-t_p|>u\}\le 2p\exp(-nc_1^2u^2/2).
\]
The signed standardized differences contain the additional term $(s_i-s_h)\mu_j$. Since absolute values and order statistics are $1$-Lipschitz in the maximum norm,
$|\wh q_j(\soo)/D_{jj}-\tilde q_j|\le\max_{i<h}|s_i-s_h|\,|\mu_j|$.
This proves~\eqref{eq:pqrtail}. The shift vanishes for equal signs and is $O(\sqrt{L/n})$ under~\eqref{eq:range} since $\beta_p\gtrsim1$. Taking $u=C_2\sqrt{L/n}$ for large $C_2$ gives $\wh q_j(\soo)=t_pD_{jj}\{1+\OP(\sqrt{L/n})\}$ uniformly in $j$. The relative error bound follows by substitution into~\eqref{eq:pqrD}.
\end{proof}

Take independent $\bm g_i\sim\N_p(\bm0,\mat I_p)$, independent of the $A_i$, and represent $\bm U_i=\bm g_i/\nn{\bm g_i}_2$. Set
\[
 \bm G_i=s_i\mat R^{1/2}\bm g_i,\quad
 B_i=A_i\nn{\bm g_i}_2/\sqrt p,\quad v_i=s_iB_i,\quad
 s_i\mat D^{-1}\bm X_i=B_i^{-1}(\bm G_i+v_i\muu).
\]
Let $\mat G$ have rows $\bm G_i^\top$ and write $\bm v=(v_1,\ldots,v_n)^\top$. Define
\[
 \ell_i^\circ=p^{-1}\nn{\bm G_i}_2^2-1,\quad
 \bm\ell^\circ=(\ell_i^\circ)_{i=1}^n,\quad
 \mat E=(G_{ij}^2-1)_{i,j},\quad
 \gamma_{np}=\sqrt L\,(n^{-1/2}+p^{-1/4}).
\]
The continuity of the marginal laws gives $c_j(\soo)>0$ almost surely. Suppressing $\soo$, we normalize the scaled observations by a common factor. Write $\bm a=(a_1,\ldots,a_p)^\top$ and $\mat P=\diag(\bm a)$, where
\[
 a_j=\frac{D_{jj}/c_j}{\{p^{-1}\sum_k(D_{kk}/c_k)^2\}^{1/2}}.
\]
Let $\bm m$ be a spatial median of $\bm y_i=B_i^{-1}\mat P(\bm G_i+v_i\muu)$. Write $\mathcal E_{\soo}$ for the event that the median is unique and all fitted distances and score denominators are positive. On $\mathcal E_{\soo}$ define $d_i$ by
\[
 1+d_i=\frac{\sqrt p}{\nn{\mat P(\bm G_i+v_i\muu)-B_i\bm m}_2}.
\]
The inverse distances on $\mathcal E_{\soo}$ are $B_i(1+d_i)/\sqrt p$. Set $\bm d=\bm0$ on $\mathcal E_{\soo}^c$.

\begin{lemma}\label{lem:weight}
Under Assumptions~\ref{as:model} and~\ref{as:dep} and~\eqref{eq:range}, for deterministic $\soo\in\{-1,1\}^n$,
\[
 \max_j|a_j^2-1|=\OP(\sqrt{L/n}),\qquad
 \nn{\bm m}_2=\OP(\sqrt{p/n}),\qquad
 \nn{\bm d+\bm\ell^\circ/2}_2=\OP(\gamma_{np}),\qquad
 \nn{\bm d}_2=\OP(1).
\]
Furthermore, $\Pp(\mathcal E_{\soo})\to1$.
\end{lemma}

\prf{Lemma~\ref{lem:weight}}
Lemma~\ref{lem:pqr} gives $D_{jj}/c_j=r_D\{1+\OP(\sqrt{L/n})\}$ uniformly in $j$. Cancellation of $r_D$ in $a_j$ gives the first bound. Assumption~\ref{as:model}, the chi-square tail bound and~\eqref{eq:range} imply
\[
 \nn{\muu}_2=O(p^{1/4}/\sqrt n)=o(1),\quad
 \max_i B_i=\OP(\sqrt L),\quad
 \sum_i B_i^4=\OP(n),\quad
 \frac1n\sum_i v_i=\bar s\beta_p+\OP(n^{-1/2}+p^{-1}).
\]
For the last relation, use $\E\nn{\bm g_i}_2/\sqrt p=1+O(p^{-1})$ and $\Var(v_i)=O(1)$.

The map $\bm g\mapsto\nn{\mat R^{1/2}\bm g}_2$ has Lipschitz constant $\nn{\mat R}_{\rm op}^{1/2}=O(1)$. Gaussian concentration \citep[Theorem~5.6]{blm2013} and a union bound give $\max_i|\nn{\bm G_i}_2-\E\nn{\bm G_i}_2|=\OP(\sqrt L)$. As $\Var(\nn{\bm G_i}_2)=O(1)$ and $\E\nn{\bm G_i}_2^2=p$, we have $\E\nn{\bm G_i}_2=\sqrt p+O(p^{-1/2})$. Together with row independence and $\E(\ell_i^\circ)^2=2\tr(\mat R^2)/p^2$, this gives
\begin{equation}\label{eq:rad}
 \nn{\bm\ell^\circ}_\infty=\OP(\sqrt{L/p}),\quad
 \nn{\bm\ell^\circ}_2=\OP(\sqrt{n/p}),\quad
 n^{-1}\textstyle\sum_i \ell_i^\circ=\OP((np)^{-1/2}).
\end{equation}
Since $\mat G$ has the law of $\mat Z\mat R^{1/2}$ for an $n\times p$ matrix $\mat Z$ of independent standard normal entries, \citet[Corollary~5.35]{vershynin2012} gives $\nn{\mat G}_{\rm op}=\OP(\sqrt n+\sqrt p)=\OP(\sqrt p)$.

Let $\bm u_i=\bm y_i/\nn{\bm y_i}_2$ and let $\mat U_0$ have these rows transposed. Uniformly in $i$, $\nn{\mat P(\bm G_i+v_i\muu)}_2/\sqrt p=1+\op(1)$ by~\eqref{eq:rad} and the scale bound. Hence
\[
 \nn{\mat U_0}_{\rm op}\le
 \frac{\nn{\mat P}_{\rm op}(\nn{\mat G}_{\rm op}+\nn{\bm v}_2\nn{\muu}_2)}
      {\min_i\nn{\mat P(\bm G_i+v_i\muu)}_2}=\OP(1),\qquad
 \nn{\textstyle\sum_i\bm u_i}_2=\OP(\sqrt n).
\]
By Assumption~\ref{as:model} and concentration of $\nn{\bm g_i}_2$, at least $n/2$ indices satisfy $B_i\ge c/2$ and hence $\nn{\bm y_i}_2\le C_2\sqrt p$ with probability tending to one. Denote their index set by $I$. Resolving $\bm x$ along and perpendicular to each $\bm u_i$ yields
\[
 \nn{\bm y_i-\bm x}_2-\nn{\bm y_i}_2+\bm u_i^\top\bm x
 \ge\frac{\nn{\bm x}_2^2-(\bm u_i^\top\bm x)^2}{2(\nn{\bm y_i}_2+\nn{\bm x}_2)} .
\]
Consequently on $\nn{\bm x}_2=t$ the increase over the objective at zero is at least
\[
 -t\nn{\textstyle\sum_i\bm u_i}_2+
 \frac{t^2(|I|-\nn{\mat U_0}_{\rm op}^2)}{2(C_2\sqrt p+t)}.
\]
For every $\epsilon>0$ we can choose $C_3$ so that the lower bound at $t=C_3\sqrt{p/n}$ is positive with probability at least $1-\epsilon$ for all sufficiently large $n$. Convexity gives $\nn{\bm m}_2=\OP(\sqrt{p/n})$. Since $\min_i\nn{\bm y_i}_2\gtrsim\sqrt{p/L}$ with probability tending to one, $\nn{\bm m}_2/\min_i\nn{\bm y_i}_2=\op(1)$.

Since $\tr\mat R=p$ and $\nn{\mat R}_{\rm op}\le C$, its rank is at least $p/C$. Independent observations from~\eqref{eq:model} are almost surely noncollinear for large $p$, even after the invertible scaling. Thus the median is unique. Continuity of each marginal law excludes zero columns almost surely. Hence $\Pp(\mathcal E_{\soo})\to1$.

The rows of $\mat E$ have covariance $\mat J=(2\rho_{jk}^2)_{j,k}$ with $\nn{\mat J}_{\rm op}\le2\max_j\sum_k\rho_{jk}^2\le C$. Thus
\[
 \E\sum_{i\ne h}(\mat E\mat E^\top)_{ih}^2=n(n-1)\tr(\mat J^2)=O(n^2p).
\]
For a Gaussian vector $\bm Y$ with covariance $\mat S$, the Gaussian Poincar\'e inequality \citep[Theorem~3.20]{blm2013} applied to $\bm g\mapsto f(\E\bm Y+\mat S^{1/2}\bm g)$ yields $\Var\{f(\bm Y)\}\le\nn{\mat S}_{\rm op}\E\nn{\nabla f(\bm Y)}_2^2$ for any polynomial $f$. In particular,
\[
 \Var\{\textstyle\sum_j(G_{ij}^2-1)^2\}
 \le16\nn{\mat R}_{\rm op}\sum_j\E\{G_{ij}^2(G_{ij}^2-1)^2\}=O(p).
\]
It follows that $\nn{\mat E\mat E^\top-2p\mat I_n}_{\rm F}=\OP(n\sqrt p)$ and
\begin{equation}\label{eq:opE}
 \nn{\mat E}_{\rm op}=\OP(\sqrt p+\sqrt n\,p^{1/4}),\qquad
 \frac{\nn{\mat E(\bm a^2-\bm 1_p)}_2}{p}=\OP(\gamma_{np}).
\end{equation}
For the second bound we used $\nn{\bm a^2-\bm 1_p}_2=\OP(\sqrt{pL/n})$ and the operator norm bound for $\mat E$.

On $\mathcal E_{\soo}$ set $h_i=(1+d_i)^{-2}-1$ and $\bm b_i=v_i\mat P\muu-B_i\bm m$. Because $\sum_j(a_j^2-1)=0$,
\[
 h_i-\ell_i^\circ=p^{-1}\{[\mat E(\bm a^2-\bm 1_p)]_i+
                 2\bm G_i^\top\mat P\bm b_i+\nn{\bm b_i}_2^2\}.
\]
The Euclidean norms of the last two terms, viewed as vectors indexed by $i$ and divided by $p$, are bounded up to constants by
\[
 \frac{\max_i B_i\,\nn{\mat G}_{\rm op}}p(\nn{\muu}_2+\nn{\bm m}_2)
 =\OP(\sqrt{L/n}),\qquad
 \frac{(\sum_iB_i^4)^{1/2}}p(\nn{\muu}_2+\nn{\bm m}_2)^2=\OP(n^{-1/2}).
\]
By~\eqref{eq:rad} and~\eqref{eq:opE}, $\nn{\bm h-\bm\ell^\circ}_2=\OP(\gamma_{np})$, $\nn{\bm h}_2=\OP(1)$ and $\nn{\bm h}_\infty=\OP(\gamma_{np})$. Taylor expansion on $\nn{\bm h}_\infty\le1/2$ gives
\[
 \nn{\bm d+\bm\ell^\circ/2}_2\le\tfrac12\nn{\bm h-\bm\ell^\circ}_2+
          C\nn{\bm h}_\infty\nn{\bm h}_2=\OP(\gamma_{np}).\qedhere
\]
\end{proof}

\subsection{Reduction of the studentized powers}\label{sec:reduce}
In the representation of Section~\ref{sec:fit}, define
\[
 \zz=n^{-1/2}\mat G^\top\bm 1_n,\qquad
 \bm W_1=n^{-1/2}\mat G^\top\bm\ell^\circ,\qquad
 V_j^\circ=n^{-1}\sum_i G_{ij}^2,\qquad
 \bm x=\zz+\bar s\dd.
\]
Then $\zz\sim\N_p(\bm0,\mat R)$. The linear terms in the expansion of each power sum involve projections of $\bm W_1$ and $\bm V^\circ-\bm 1_p$ onto functions of $\zz$.

\begin{lemma}\label{lem:project}
Let the rows of $\mat G$ be independent $\N_p(\bm0,\mat R)$ with $\mat R$ a correlation matrix of bounded spectral norm. If $n,p\to\infty$ and $\bm f=\bm f(\zz)$ satisfies $\nn{\bm f}_2=\OP(\sqrt p)$, then
\[
 p^{-1/2}\bm f^\top\bm W_1=\OP(n^{-1/2}+p^{-1/2}),\qquad
 p^{-1/2}\bm f^\top(\bm V^\circ-\bm 1_p)=\OP(\sqrt p/n+n^{-1/2}).
\]
\end{lemma}

\prf{Lemma~\ref{lem:project}}
Conditionally on $\zz$, write $\bm G_i=\bm u+\bm e_i$ with $\bm u=\zz/\sqrt n$. Gaussian projection gives
\[
 \E(\bm e_i\mid\zz)=\bm0,\qquad
 \Cov(\bm e_i,\bm e_h\mid\zz)=(\ind_{\{i=h\}}-1/n)\mat R.
\]
Expanding the cubic polynomial and using vanishing odd moments yields
\[
 \E(\bm W_1\mid\zz)
 =\frac{\zz}n\left(\frac{\nn{\zz}_2^2}{p}-1\right)
   +\frac{2(1-1/n)}p\mat R\zz .
\]
Its norm is $\OP(n^{-1}+p^{-1/2})$ since $\Var(\nn{\zz}_2^2)=2\tr(\mat R^2)=O(p)$. Conditional on $\zz$, the vector $\bm f$ is fixed. The gradient with respect to $\bm G_i$ of $\bm f^\top\bm W_1/\sqrt p$ is
\[
 (np)^{-1/2}\{\ell_i^\circ\bm f+2\bm G_i(\bm f^\top\bm G_i)/p\}.
\]
The residual covariance has bounded operator norm. By conditional Gaussian moments,
\begin{align*}
 \E\{(\ell_i^\circ)^2\mid\zz\}
 &=\frac{2(1-1/n)^2\tr(\mat R^2)+4(1-1/n)\bm u^\top\mat R\bm u}{p^2}
   +\frac{(\nn{\zz}_2^2/p-1)^2}{n^2}=\OP(p^{-1}),\\
 \E\{\nn{\bm G_i}_2^2(\bm f^\top\bm G_i)^2\mid\zz\}
 &\le\{\E(\nn{\bm G_i}_2^4\mid\zz)\E((\bm f^\top\bm G_i)^4\mid\zz)\}^{1/2}\\
 &\le C(p+\nn{\bm u}_2^2)\{\nn{\bm f}_2^2+(\bm f^\top\bm u)^2\}
   =\OP\{p^2(1+p/n)\}.
\end{align*}
The conditional Gaussian Poincar\'e inequality now gives
\[
 \Var(\bm f^\top\bm W_1/\sqrt p\mid\zz)
 \le\frac C{np}\sum_i\E\left\{(\ell_i^\circ)^2\nn{\bm f}_2^2+
          \frac{\nn{\bm G_i}_2^2(\bm f^\top\bm G_i)^2}{p^2}\,\bigg|\,\zz\right\}
 =\OP(p^{-1}+n^{-1}).
\]
For the second assertion, rotate the rows so that the first row is $\zz^\top$. The remaining rows are i.i.d. $\N_p(\bm0,\mat R)$ and independent of $\zz$. Therefore
\[
 \E(\bm V^\circ-\bm 1_p\mid\zz)=(\zz^2-\bm 1_p)/n,\qquad
 \Cov(\bm V^\circ\mid\zz)=2(n-1)(\rho_{jk}^2)_{j,k}/n^2 .
\]
The conditional mean has norm $\OP(\sqrt p/n)$ and the covariance has spectral norm $O(1/n)$. Both assertions follow by conditional Chebyshev's inequality and $\nn{\bm f}_2=\OP(\sqrt p)$.
\end{proof}

\begin{lemma}\label{lem:reduce}
Under Assumptions~\ref{as:model} and~\ref{as:dep} and~\eqref{eq:range}, for each deterministic sign vector $\soo$ and each $q\in\qset$, the scores computed on the signed observations satisfy
\[
 \nn{\bm T-\bm x}_\infty=\op(L^{-1/2}),\qquad
 p^{-1/2}\sum_{j=1}^p(T_j^q-x_j^q)=\op(1).
\]
\end{lemma}

\prf{Lemma~\ref{lem:reduce}}
On $\mathcal E_{\soo}$, cancellation of the common multiplier and coordinate scale in~\eqref{eq:student} gives $T_j=N_j/\sqrt{P_j}$ with
\[
 N_j=\frac1{\sqrt n}\sum_i(1+d_i)(G_{ij}+v_i\mu_j),\qquad
 P_j=\frac1n\sum_i(1+d_i)^2(G_{ij}+v_i\mu_j)^2 .
\]
Let $\bm e=\bm d+\bm\ell^\circ/2$. Lemma~\ref{lem:weight} gives
\begin{align*}
 \bm N&=\bm x-\bm W_1/2+\bm r,\\
 \bm r&=n^{-1/2}\mat G^\top\bm e+
 \sqrt n\,\muu\{n^{-1}\textstyle\sum_i v_i-\bar s\beta_p+n^{-1}\bm d^\top\bm v\},\\
 \nn{\bm r}_2
 &=\OP\{\sqrt{p/n}\,\gamma_{np}+p^{1/4}(n^{-1/2}+p^{-1})\}=\op(1).
\end{align*}
Here $\sqrt{p/n}\,\gamma_{np}=\sqrt{pL}/n+(\sqrt p\,L/n)^{1/2}$. Also $\max_j\nn{\mat G_{\cdot j}}_2/\sqrt n=\OP(1)$ by chi-square tails, so $\nn{\bm r}_\infty=\OP(\gamma_{np}+\sqrt{L/n})$.

Equation~\eqref{eq:rad} gives $\nn{\bm W_1}_2\le n^{-1/2}\nn{\mat G}_{\rm op}\nn{\bm\ell^\circ}_2=\OP(1)$. By row symmetry, $\bm W_1$ has the same law as $n^{-1/2}\sum_i\epsilon_i\bm G_i\ell_i^\circ$ for independent Rademacher signs $\epsilon_i$ independent of $\mat G$. Since $\max_j\sum_iG_{ij}^2(\ell_i^\circ)^2\le n\max_jV_j^\circ\nn{\bm\ell^\circ}_\infty^2=\OP(nL/p)$, Hoeffding's inequality \citep[Theorem~2.8]{blm2013} conditional on $\mat G$ and a union bound yield $\nn{\bm W_1}_\infty=\OP(L/\sqrt p)$.

For $\bm u=\bm P-\bm V^\circ$, the contribution of the shift to $|u_j|$ is bounded by
\[
 (1+\nn{\bm d}_\infty)^2
 \{2|\mu_j|\sqrt{V_j^\circ}\nn{\bm v}_2/\sqrt n+\mu_j^2\nn{\bm v}_2^2/n\}.
\]
Its norm is $\OP(\nn{\muu}_2)=\op(1)$. For the unshifted part, $\bm d=-\bm\ell^\circ/2+\bm e$ and~\eqref{eq:opE} give
\begin{align*}
 \left\|\left(\frac1n\sum_i d_iG_{ij}^2\right)_{j=1}^p\right\|_2
 &\le\sqrt p\left|\frac1n\sum_i d_i\right|
     +\frac{\nn{\mat E}_{\rm op}\nn{\bm d}_2}{n}\\
 &=\OP\left(n^{-1/2}+\sqrt{p/n}\,\gamma_{np}
               +\sqrt p/n+p^{1/4}/\sqrt n\right)=\op(1),\\
 \left\|\left(\frac1n\sum_i d_i^2G_{ij}^2\right)_{j=1}^p\right\|_2
 &\le\frac{\sqrt p}n\nn{\bm d}_2^2\max_{i,j}G_{ij}^2=\OP(\sqrt p\,L/n)=\op(1).
\end{align*}
Thus $\nn{\bm u}_2=\op(1)$. The unshifted perturbation is bounded entrywise by $(2\nn{\bm d}_\infty+\nn{\bm d}_\infty^2)\max_j V_j^\circ$. Since $\max_j|V_j^\circ-1|=\OP(\sqrt{L/n})$, we obtain
\[
 \nn{\bm P-\bm 1_p}_\infty=\OP(\gamma_{np}+\sqrt{L/n})=\op(1),\qquad
 \Pp\{\mathcal E_{\soo},~1/2\le\min_j P_j\le\max_j P_j\le3/2\}\to1.
\]
On this event $|P_j^{-1/2}-1|\le\sqrt2\,|P_j-1|$. Since $\nn{\bm x}_\infty=\OP(\sqrt L)$ and $n\gg\sqrt p\,L$,
\begin{align*}
 \nn{\bm T-\bm x}_\infty
 &\le\sqrt2\big\{\nn{\bm N-\bm x}_\infty+\nn{\bm x}_\infty\nn{\bm P-\bm 1_p}_\infty\big\}\\
 &=\OP\{\sqrt L\,\gamma_{np}+L/\sqrt p\}=\op(L^{-1/2}).
\end{align*}

Set $\bm y=\bm N-\bm x$ and $\bm z=\bm P-\bm 1_p$. For every fixed positive integer $k$,
\[
 \sum_j|\delta_j|^{2k}\le\nn{\dd}_\infty^{2k-2}\nn{\dd}_2^2=O(\sqrt p\,L^{k-1}),\qquad
 \nn{\bm x^k}_2=\OP(\sqrt p).
\]
In addition, $\nn{\bm y}_2=\OP(1)$, $\nn{\bm y}_\infty=\op(1)$ and
\[
 \nn{\bm z^2}_2\le 2\nn{(\bm V^\circ-\bm 1_p)^2}_2+2\nn{\bm u}_2^2
      =\OP(\sqrt p/n)+\op(1)=\op(1),
\]
because $\E(V_j^\circ-1)^4=12/n^2+48/n^3$. On $\nn{\bm y}_\infty\le1$ and $\nn{\bm z}_\infty\le1/2$, Taylor's formula gives
\[
 \left|T_j^q-x_j^q-qx_j^{q-1}y_j+\tfrac q2 x_j^q z_j\right|
 \le C_q(1+|x_j|^q)(y_j^2+z_j^2).
\]
After summation and division by $\sqrt p$ the bound is $\OP(1)(\nn{\bm y}_\infty\nn{\bm y}_2+\nn{\bm z^2}_2)=\op(1)$. The linear terms in $\bm r$ and $\bm u$ are $\op(1)$ by Cauchy--Schwarz. The remaining contribution is
\[
 -\frac q{2\sqrt p}
 \{(\bm x^{q-1})^\top\bm W_1+(\bm x^q)^\top(\bm V^\circ-\bm 1_p)\}
 =\OP(n^{-1/2}+p^{-1/2}+\sqrt p/n)
\]
by Lemma~\ref{lem:project}. Assumption~\ref{as:dep} makes this bound $\op(1)$.
\end{proof}

\subsection{Gaussian power sums and the maximum}\label{sec:gauss}

Let $H_d$ denote the probabilists' Hermite polynomial defined by
$\exp(tz-t^2/2)=\sum_{d\ge0}H_d(z)t^d/d!$. Let $\mathcal D$ collect the even integers from $2$ to $\max\qset$. For $\zz\sim\N_p(\bm0,\mat R)$ put
\[
 F_d=p^{-1/2}\sum_jH_d(Z_j),\qquad
 M_Z=\max_j Z_j^2-b_p,\qquad \bm F=(F_d)_{d\in\mathcal D}.
\]

\begin{lemma}\label{lem:gauss}
Suppose $\mat R$ satisfies the conditions in Assumption~\ref{as:dep}. As $p\to\infty$,
\[
 (\bm F,M_Z)\conv ((Y_d)_{d\in\mathcal D},G),\qquad
 Y_d\sim\N(0,d!\kappa_d),\quad G\sim F_\infty ,
\]
with all limiting variables mutually independent.
\end{lemma}

\prf{Lemma~\ref{lem:gauss}}
Since $\max_j\sum_k\rho_{jk}^2\le\nn{\mat R}_{\rm op}^2=O(1)$ and
$\max_{j\ne k}|\rho_{jk}|\le\rho_*<1$, \citet[Lemma~6]{cai2014}
give $M_Z\conv G$.

Let $\bm h_d=(H_{d-1}(Z_j))_{j=1}^p$, $\bm w_d=\mat R\bm h_d$ and
$J=\arg\max_j|Z_j|$. For fixed $\bm t,v$ set
$f=\exp\{\mathrm i(u\bm t^\top\bm F+vM_Z)\}$, where $\mathrm i^2=-1$.
Gaussian integration by parts in the independent coordinates of
$\zz=\mat R^{1/2}\bm g$, $\bm g\sim\N_p(\bm0,\mat I_p)$, and the Hermite recurrence yield
\begin{align*}
 \E(F_df)&=p^{-1/2}\sum_{j,k}\rho_{jk}\E\{H_{d-1}(Z_j)\partial_k f(\zz)\}\\
 &=\mathrm i u\sum_{e\in\mathcal D}t_e\E(f A_{de})+\mathrm i v\E(fD_d^*),\\
 A_{de}&=\frac e p\bm h_d^\top\bm w_e,\qquad
 D_d^*=\frac{2Z_J}{\sqrt p}w_{d,J}.
\end{align*}
The function $f$ is locally Lipschitz with polynomially bounded weak derivatives, and
$J$ is unique almost surely because $|\rho_{jk}|<1$ for $j\ne k$.

The Hermite identity $\E H_a(Z_j)H_b(Z_k)=\ind_{\{a=b\}}a!\rho_{jk}^a$
gives $\E A_{de}=\ind_{\{d=e\}}d!\kappa_{d,p}$ and
\[
 \E w_{d,j}^2=(d-1)!\{\mat R(\rho_{k\ell}^{d-1})_{k,\ell}\mat R\}_{jj}=O_d(1).
\]
For $d>2$ the absolute row sums of $(\rho_{k\ell}^{d-1})_{k,\ell}$
are bounded by $\nn{\mat R}_{\rm op}^2$, and for $d=2$ the matrix is $\mat R$.
Each $w_{d,j}$ belongs to the $(d-1)$st Wiener chaos, so hypercontractivity
\citep[Proposition~1.3.1 and (1.24)]{nualart2019} gives
$\max_j\E w_{d,j}^4=O_d(1)$.
Writing $\mat L_d=\diag((d-1)H_{d-2}(Z_j):1\le j\le p)$, the Gaussian
Poincar\'e inequality and Cauchy--Schwarz yield
\[
 \Var A_{de}\le C_e p^{-2}
 \E\nn{\mat L_d\bm w_e+\mat L_e\bm w_d}_2^2=O_{d,e}(p^{-1}).
\]
Also, $\E\max_j Z_j^2=O(L)$ by the Gaussian tail bound, whence
\[
 \E|D_d^*|\le 2p^{-1/2}(\E\max_j Z_j^2)^{1/2}
       \left(\textstyle\sum_j\E w_{d,j}^4\right)^{1/4}
       =O_d(p^{-1/4}\sqrt L).
\]
For $\phi_p(u)=\E f$ and $a_p=\sum_d t_d^2d!\kappa_{d,p}$ these bounds imply
$\phi_p'(u)+u a_p\phi_p(u)=o(1)$ uniformly on $[0,1]$.
Integrating after multiplication by $\exp(a_pu^2/2)$ gives
$\phi_p(1)=\exp(-a_p/2)\phi_p(0)+o(1)$. Since $\kappa_{d,p}\to\kappa_d$
and $\phi_p(0)\to\E\exp(\mathrm i vG)$, this proves the joint limit.
\end{proof}

\prf{Theorem~\ref{th:joint}}
Take $\soo=\bm 1_n$ in Lemma~\ref{lem:reduce}. Multiplying the generating function by $\exp(t^2/2)$ gives
\[
 Z_j^q-m_q=\sum_{d\in\mathcal D}a_{qd}H_d(Z_j),\qquad
 p^{-1/2}\sum_j(Z_j^q-m_q)=\sum_d a_{qd}F_d.
\]
The centered contribution of the shifts is
\[
 R_q=p^{-1/2}\sum_j\{(Z_j+\delta_j)^q-Z_j^q\}-\Delta_q(\dd).
\]
The Gaussian Poincar\'e inequality gives
\[
 \Var R_q\le\frac{C_q}p\sum_j\E\{(Z_j+\delta_j)^{q-1}-Z_j^{q-1}\}^2
 \le\frac{C_q}p\sum_j(\delta_j^2+|\delta_j|^{2q-2})
 =O\{p^{-1/2}(1+L^{q-2})\}.
\]
Since $\E R_q=0$, the convergence of the centered power sums follows from Lemma~\ref{lem:gauss}. The maximum differs from $\max_j(Z_j+\delta_j)^2-b_p$ by $\op(1)$, as $\nn{\zz+\dd}_\infty=\OP(\sqrt L)$.

Let $I_p=\{j:|\delta_j|>L^{-1}\}$. Then $|I_p|\le L^2\nn{\dd}_2^2=O(\sqrt p\,L^2)$. For fixed $x$ and $u=\sqrt{b_p+x}$,
\[
 \Pp(\max_{j\in I_p}|Z_j|>u)\le2|I_p|\barF(u)=o(1),\qquad
 \max_{j\notin I_p}|(Z_j+\delta_j)^2-Z_j^2|\le 2\nn{\zz}_\infty/L+L^{-2}=\op(1).
\]
Under~\eqref{eq:weak} choose $c_0<1-1/\sqrt2$ so that $\nn{\dd}_\infty\le c_0\sqrt{2L}$ eventually. Then
\[
 \Pp(\max_{j\in I_p}|Z_j+\delta_j|>u)
 \le2|I_p|\barF(u-c_0\sqrt{2L})
 \le p^{1/2-(1-c_0)^2+o(1)}=o(1).
\]
It follows that $\max_{j\notin I_p} Z_j^2-b_p\conv G$. Letting $x\to-\infty$ after $p\to\infty$ shows that both maxima are attained outside $I_p$ with probability tending to one. Their difference is $\op(1)$.

Finally, if $|\delta_{j_0}|\ge(1+\epsilon)\sqrt{2L}$ for some $\epsilon>0$, then
\[
 |T_{j_0}|\ge(1+\epsilon)\sqrt{2L}-|Z_{j_0}|-\op(1),\qquad
 Z_{j_0}\sim\N(0,1)
\]
for any deterministic maximizing index $j_0$. This gives $M\conp+\infty$.
\end{proof}

\prf{Proposition~\ref{pr:orth}}
Take $\soo=\bm 1_n$ and work on $\mathcal E_{\soo}$. Write $B_{rj}=\sum_i b_{ij}^r$. From $\min_jP_j\conp1$ and the numerator representation,
\[
 b_{ij}=\frac{(1+d_i)(G_{ij}+v_i\mu_j)}{\sqrt{nP_j}},\qquad
 \max_{i,j}|b_{ij}|=\OP(\sqrt{L/n}),\quad
 \max_j|B_{rj}|\le\max_{i,j}|b_{ij}|^{r-2}=\OP(L/n)
\]
for $4\le r\le6$. For $r=3$, expanding the fourth moment of the independent centered summands gives, uniformly over $j$,
\[
 \E\left\{\sum_i(G_{ij}^6-15)\right\}^4=O(n^2),\qquad
 \Pp\left(\max_j\sum_i G_{ij}^6>16n\right)\le Cp/n^2=o(1).
\]
Randomizing the Gaussian row signs as in Lemma~\ref{lem:reduce}, now with coefficients $G_{ij}^3$, gives
\[
 \Pp\left(\max_j\left|\sum_i G_{ij}^3\right|>t\right)
 \le Cp/n^2+2p\exp\{-t^2/(32n)\}.
\]
For $\nn{\bm d}_\infty\le1/2$, the terms due to the fitted weights and the location shift satisfy
\begin{align*}
 \max_j\left|\sum_i\{(1+d_i)^3-1\}G_{ij}^3\right|
 &\le C\nn{\bm d}_2\max_j\left(\sum_i G_{ij}^6\right)^{1/2}=\OP(\sqrt n),\\
 \max_j\sum_i\left|(G_{ij}+v_i\mu_j)^3-G_{ij}^3\right|
 &\le C\nn{\muu}_\infty\max_j\sum_i(|G_{ij}|^3+|v_i|^3)=\OP(\sqrt{nL}).
\end{align*}
Since $\sum_i|v_i|^3=\OP(n)$, these bounds yield $\max_j|B_{3j}|=\OP(\sqrt L/n)$. Let $e_{qj}$ be the elementary symmetric polynomial of degree $q$ in $(b_{ij})_{i=1}^n$. By the power-sum expansion of elementary symmetric functions \citep[Ch.~I, Sect.~2, (2.14$'$)]{macdonald1995}, the terms of $q!e_{qj}$ involving only $B_{1j}=T_j$ and $B_{2j}=1$ sum to $H_q(T_j)$. Each remaining monomial contains a factor $B_{rj}$ with $r\ge3$ and at most three factors $T_j$. As $|B_{rj}|\le1$ for $r\ge2$,
\[
 |q!e_{qj}-H_q(T_j)|\le
 C(1+|T_j|^3)\max_{3\le r\le6}|B_{rj}|,\qquad q\in\{2,4,6\}.
\]
By H\"older's inequality, Lemma~\ref{lem:reduce} at $q=4$ and~\eqref{eq:range},
\[
 \frac1p\sum_j|T_j|^3
 \le\left(\frac1p\sum_j T_j^4\right)^{3/4}
 =\left\{\frac1p\sum_j(Z_j+\delta_j)^4+\op(p^{-1/2})\right\}^{3/4}
 =\OP(1),
\]
since $p^{-1}\sum_j\E(Z_j+\delta_j)^4=3+O(L/\sqrt p)$. Using $O_q=p^{-1/2}\sum_j H_q(T_j)$ gives
\[
 \max_{q\in\qset}|E_q-O_q|
 \le C\sqrt p\left(1+\frac1p\sum_j|T_j|^3\right)\max_{j,~3\le r\le6}|B_{rj}|
 =\OP(\sqrt p\,L/n).
\]
Multiplication by $\mat H^{-1}$ in~\eqref{eq:H} gives~\eqref{eq:orth}, so the distributional conclusions follow from Theorem~\ref{th:joint}.
\end{proof}

\subsection{Conditional calibration and rejection probabilities}\label{sec:rank}

\prf{Theorem~\ref{th:rand}}
Let $\soo$ be a vector of independent Rademacher signs and $\zz_{\soo}=n^{-1/2}\sum_i s_i\mat R^{1/2}\bm g_i$. Conditional on $\soo$, $\zz_{\soo}$ has law $\N_p(\bm0,\mat R)$ and Lemma~\ref{lem:reduce} applies with the PQR scales of the signed sample. Since $\bar s=\OP(n^{-1/2})$, condition~\eqref{eq:range} gives
\[
 \nn{\bar s\dd}_2=\OP(p^{1/4}/\sqrt n)=\op(1),\qquad
 \nn{\bar s\dd}_\infty=\OP(\sqrt{L/n})=\op(L^{-1/2}).
\]
For each $q\in\qset$, the mean value theorem and Cauchy--Schwarz give
\[
 \frac1{\sqrt p}\sum_j|(Z_{\soo,j}+\bar s\delta_j)^q-Z_{\soo,j}^q|
 \le C_q\nn{\bar s\dd}_2
    \left\{\frac1p\sum_j(|Z_{\soo,j}|+|\delta_j|)^{2q-2}\right\}^{1/2}=\op(1).
\]
Let $\mathcal T(\bm z)$ collect $p^{-1/2}\sum_j(z_j^q-m_q)$ for $q\in\qset$ and $\max_j z_j^2-b_p$. By Lemma~\ref{lem:reduce},
\begin{equation}\label{eq:repl}
 \nn{(\bm Q^*,M^*)-\mathcal T(\zz_{\soo})}_\infty=\op(1)
\end{equation}
under the joint law of the observations and signs.

Take an independent second sign vector $\bm t$ and set $\tau=n^{-1}\soo^\top\bm t$. Given the signs, $\zz_{\soo}$ and $\zz_{\bm t}$ can be written as $\mat R^{1/2}\bm a$ and $\mat R^{1/2}\bm b$, where $\bm a$ and $\bm b$ are jointly Gaussian with $\N_p(\bm 0,\mat I_p)$ margins and cross-covariance $\tau\mat I_p$. For lower orthants $D$ and $E$, put $f_D(\bm z)=\ind_{\{\mathcal T(\bm z)\in D\}}$ and define $f_E$ analogously. The maximal correlation between the two Gaussian linear spaces is $|\tau|$. Gebelein's inequality \citep[Theorem~2.3]{nourdin2019} applied to the centered indicators yields
\[
  \left|\Cov\{f_D(\zz_{\soo}),f_E(\zz_{\bm t})\mid\soo,\bm t\}\right|\le |\tau|/4 .
\]
The conditional marginal laws are the same for every pair of sign vectors and $\E|\tau|\le n^{-1/2}$. Hence the Hermite expansion in the proof of Theorem~\ref{th:joint}, Lemma~\ref{lem:gauss} and~\eqref{eq:repl} give joint convergence of the two fitted replicates to independent copies of $(\bm W,G)$. The replicates are i.i.d. conditional on the observations, and the limiting distribution function is continuous. Both uniform convergence statements now follow from \citet[Lemma~2.3, parts (a), (e) and (f)]{bucher2019}.
\end{proof}

\prf{Theorem~\ref{th:power}}
Let $F_q(t)=\Phi(t/\sigma_q)$ for finite $q$. Write $Y_{bq}$ for the centered statistic $Q_q$ or $M$ on row $b$ of the randomization array, and $\wh F_q$ for its empirical distribution over $0\le b\le B$. The observed row changes any empirical probability by at most $1/K$. By Theorem~\ref{th:rand} and continuity,
\[
 \max_{b,q}|U_{bq}-\{1-F_q(Y_{bq})\}|
 \le\max_q\sup_t|\wh F_q(t)-F_q(t)|+1/K=\op(1).
\]
For a tie at $t$, the two endpoint ranks are determined by $\wh F_q(t-)$ and $\wh F_q(t)$, so the bound holds for every ordering of the tied values.

For $0<\epsilon<1/2$, project each argument of the cotangent onto $[\epsilon,1-\epsilon]$. The resulting combination is Lipschitz in the maximum norm with constant $\pi/\sin^2(\pi\epsilon)$. Each column of ranks is a permutation, so the projection changes at most a fraction $|\Aset|(2\epsilon+2/K)$ of the $K$ rows. The probability of changing the limiting null combination is at most $2|\Aset|\epsilon$. Applying Theorem~\ref{th:rand} to bounded Lipschitz functions of the projected combination and letting $\epsilon\downarrow0$ gives weak convergence in probability. Continuity of $H_\omega$ gives uniform convergence of the empirical distribution functions. Positivity of its density implies convergence of the empirical critical value to $c_{\omega,\alpha}$.

Set $Z_{0,\infty}=\Phi^{-1}(1-U)$. The null $p$-values $\barF(Z_{0q})$, $q\in\Aset$, have uniform margins and a Gaussian copula. Positive definiteness of $\mat V$ and independence of $U$ imply that all pairwise correlations of the underlying normal variables are strictly less than one in absolute value. For fixed $\Aset$ and positive weights summing to one, \citet[Theorems~1 and~2]{long2023} therefore give $1-H_\omega(t)\sim 1/2-\arctan(t)/\pi\sim1/(\pi t)$.

Under~\eqref{eq:weak} and finite limiting drifts, Theorem~\ref{th:joint} and the uniform rank bound give
\[
 ((U_{0q})_{q\in\qset},U_{0\infty})
 \conv ((\barF(Z_{0q}+h_q))_{q\in\qset},U).
\]
The limiting $p$-values lie in $(0,1)$ almost surely, so $C_0\conv\Ci(\bm h)$. Uniform convergence to the continuous $H_\omega$ implies that the largest empirical jump is $\op(1)$ and
\[
 P_{\Aset}=1-H_\omega(C_0)+\op(1)
     \conv 1-H_\omega\{\Ci(\bm h)\}.
\]
Since $\Ci(\bm h)$ has a density, the limiting rejection probability is $\Pp\{\Ci(\bm h)>c_{\omega,\alpha}\}$. The same rank bound gives the marginal rejection probabilities.

If $\Delta_q(\dd)\to\infty$ for some $q$ or $\liminf\nn{\dd}_\infty/\sqrt{2L}>1$, the corresponding marginal rank divided by $K$ converges to zero in probability. For every finite order, $Q_q$ is bounded below in probability because $\Delta_q(\dd)\ge0$. For the set $I_p$ defined in the proof of Theorem~\ref{th:joint}, condition~\eqref{eq:range} gives
\[
 M\ge\max_{j\notin I_p} Z_j^2-b_p-\op(1),\qquad
 \max_{j\notin I_p}Z_j^2-b_p\conv G .
\]
Thus the negative parts of the observed cotangents are tight and at least one positive part diverges in probability. Since the empirical critical value converges to $c_{\omega,\alpha}$, the combined test is consistent.
\end{proof}

\prf{Proposition~\ref{pr:four}}
Fix either set $\Aset_\pm$ and write $m$ for its size, $\Pi$ for its limiting power and $c$ for its level-$\alpha$ critical value. Put $h_\infty=0$, $Z_{0,\infty}=\Phi^{-1}(1-U)$ and
\[
 g(x)=\cot\{\pi\barF(x)\},\qquad X_q=\omega_q g(Z_{0q}+h_q),\qquad
 \Pi(\alpha)=\Pp\Big(\sum_q X_q>c\Big).
\]
By Theorem~\ref{th:power}, $c\sim1/(\pi\alpha)$. For any fixed $v>0$, let
\[
 u_q=\pi^{-1}\arctan\{\omega_q/(vc)\}\sim \omega_q\alpha/v,\qquad
 b_q=\Phi^{-1}(1-u_q)\sim\sqrt{2\ln(1/\alpha)} .
\]
Mills\textquoteright{} ratio and $h_q\ge0$ give
\[
 \Pp(X_q>vc)=\barF(b_q-h_q)
 =u_q\,\frac{b_q}{b_q-h_q}\exp(h_qb_q-h_q^2/2)\{1+o(1)\},
 \qquad \Pp(X_q<-vc)=\barF(b_q+h_q)\le u_q .
\]
Choose $k$ with $h_k=\max_q h_q$. If $h_k=0$, then $\Pi(\alpha)=\alpha$. Otherwise, the union bound gives
\[
 \Pp(X_k>2c)-\sum_{q\ne k}\Pp(X_q<-c/m)
 \le \Pi(\alpha)\le\sum_q\Pp(X_q>c/m).
\]
The subtracted sum is $O(\alpha)=o\{\Pp(X_k>2c)\}$. Taking logarithms of both bounds yields
\[
 \ln\{\Pi(\alpha)/\alpha\}=h_k\sqrt{2\ln(1/\alpha)}+o\big(\sqrt{\ln(1/\alpha)}\big).
\]
Subtracting the two expansions proves the assertion.
\end{proof}

\prf{Corollary~\ref{co:gain}}
Since $2r<b$ and $r<1/2$,
\[
 \nn{\dd}_2^2/\sqrt p\sim c_sc_a^2 L^{2r-b}\to0,\qquad
 \nn{\dd}_\infty/\sqrt{2L}=O(L^{r-1/2})\to0.
\]
Equations~\eqref{eq:drift} and~\eqref{eq:ranking} give, for each $q\in\qset$,
\[
 \Delta_q(\dd)=\frac{s a^q}{\sqrt p}\{1+O(a^{-2})\}
          \sim c_sc_a^q L^{qr-b}.
\]
For each $q\in\{2,4,6\}$, apply Theorem~\ref{th:power} with $\qset=\{q\}$. The standardized drift tends to zero if $qr<b$ and to $c_sc_a^q/\sigma_q$ if $qr=b$. If $qr>b$, the drift diverges and the marginal test is consistent. This proves the three cases of the marginal power formula.

Since $2r<b$, the choice $\qset=\{2\}$ also gives limiting power $\alpha$ for the maximum and the combination of the two endpoints. For $2r<b<6r$, the sixth-order drift diverges, so the four-component test is consistent. If $4r<b<6r$, both the quadratic and fourth-order drifts vanish. Applying Theorem~\ref{th:power} with $\qset=\{2,4\}$ then gives limiting power $\alpha$ for the combination without the sixth power.
\end{proof}

\subsection{Power comparisons with spatial signs}\label{sec:sign}

\prf{Theorem~\ref{th:sign}}
We first approximate the spatial signs for all shifts satisfying~\eqref{eq:range}. Condition on the shifts and fix $\soo$. In the notation of Sections~\ref{sec:fit} and~\ref{sec:reduce}, let $t_j=D_{jj}/r_D$, $\mat F=\diag(t_1^2,\ldots,t_p^2)$ and $\bm\xi_i=\bm G_i+v_i\muu$. Then
\[
 s_iY_{ij}^\circ=t_j(1+e_i)\xi_{ij},\qquad
 1+e_i=(\bm\xi_i^\top\mat F\bm\xi_i/p)^{-1/2},\qquad
 \ell_i=\bm G_i^\top\mat F\bm G_i/p-1.
\]
Since $\tr(\mat F\mat R)=p$ and $\nn{\mat F}_{\rm op}=O(1)$, the argument for~\eqref{eq:rad} applied to $\mat F^{1/2}\bm G_i$ gives the same bounds for $\bm\ell$ as for $\bm\ell^\circ$. Taylor expansion and the bounds in the proof of Lemma~\ref{lem:weight} give, with probability tending to one,
\[
 \nn{\bm e+\bm\ell/2}_2\le C\left\{
 \frac{\nn{\bm v}_\infty\nn{\mat G}_{\rm op}\nn{\muu}_2+
       \nn{\bm v^2}_2\nn{\muu}_2^2}{p}
 +\nn{\bm\ell}_\infty\nn{\bm\ell}_2\right\}
 =\OP(\sqrt{L/n}).
\]
Write $b_{ij}^\circ=(1+e_i)\xi_{ij}/\sqrt n$, $N_j=\sum_i b_{ij}^\circ$, $P_j=\sum_i(b_{ij}^\circ)^2$ and $\bm J=n^{-1/2}\mat G^\top\bm\ell$. Thus $T_j^{\rm S}=t_jN_j$ on the signed sample. Substituting $e_i$ for $d_i$ in the numerator and denominator expansions in the proof of Lemma~\ref{lem:reduce} yields
\begin{align*}
 \bm N-\bm x&=-\bm J/2+\bm r,\qquad
 \nn{\bm r}_2=\OP(\sqrt{pL}/n+p^{1/4}/\sqrt n)=\op(1),\\
 \nn{\bm N-\bm x}_\infty&=\OP(L/\sqrt p+\sqrt{L/n})=\op(L^{-1/2}),\\
 \nn{\bm P-\bm V^\circ}_2&=\OP(p^{1/4}/\sqrt n+\sqrt p\,L/n)=\op(1).
\end{align*}
Indeed, $\bm r=n^{-1/2}\mat G^\top(\bm e+\bm\ell/2)+\sqrt n\,\muu\{n^{-1}\sum_i(1+e_i)v_i-\bar s\beta_p\}$. The row sign argument of Lemma~\ref{lem:reduce} gives $\nn{\bm J}_\infty=\OP(L/\sqrt p)$ and~\eqref{eq:opE} bounds $\nn{\mat E^\top\bm e}_2/n$ in the last line.

For $\bm f=\bm f(\zz)$ with $\nn{\bm f}_2=\OP(\sqrt p)$, the conditional mean and gradient in Lemma~\ref{lem:project} become
\[
 \E(\bm J\mid\zz)=\frac{\zz}{n}\left(\frac{\zz^\top\mat F\zz}{p}-1\right)
       +\frac{2(1-1/n)}p\mat R\mat F\zz,\qquad
 \nabla_{\bm G_i}\frac{\bm f^\top\bm J}{\sqrt p}
 =\frac{\ell_i\bm f+2\mat F\bm G_i(\bm f^\top\bm G_i)/p}{\sqrt{np}},
\]
where the gradient holds $\bm f$ fixed. Since $\tr\{(\mat F\mat R)^2\}=O(p)$ and $\nn{\mat F}_{\rm op}=O(1)$, the conditional second moment of $\ell_i$ is $\OP(p^{-1})$ and the same Poincar\'e bound gives $\Var(\bm f^\top\bm J/\sqrt p\mid\zz)=\OP(p^{-1}+n^{-1})$. Consequently,
\[
 p^{-1/2}\bm f^\top(\bm N-\bm x)=\op(1),\qquad
 p^{-1/2}\bm f^\top(\bm P-\bm 1_p)=\op(1),
\]
the second assertion following from Lemma~\ref{lem:project} for $\bm V^\circ$.

Let $e_{qj}^\circ$ be the elementary symmetric polynomial of degree $q$ in $(b_{ij}^\circ)_i$. Since $\nn{\bm e}_2=\OP(1)$ and $\max_j|P_j-1|=\op(1)$, the bounds on the cubic and higher powers in the proof of Proposition~\ref{pr:orth} apply. Keeping $P_j$ as the second power sum in that expansion gives
\[
 q!e_{qj}^\circ=P_j^{q/2}H_q(N_j/\sqrt{P_j})+R_{qj},\qquad
 p^{-1/2}\sum_j|R_{qj}|=\OP(\sqrt p\,L/n).
\]
Expand the polynomial on the right and $N_j^q$ at $(x_j,1)$. The two projection bounds control the linear terms after weighting by $t_j^q$. As in Lemma~\ref{lem:reduce}, the remaining terms are $\op(1)$ since $\nn{(\bm N-\bm x)^2}_2+\nn{(\bm P-\bm 1_p)^2}_2=\op(1)$ and $\nn{\bm x^k}_2=\OP(\sqrt p)$ for fixed $k$. Thus, on the signed sample,
\[
 \frac{S_q^{\rm S}-m_q\sum_jt_j^q}{\sqrt p}
 =\frac1{\sqrt p}\sum_j t_j^q(x_j^q-m_q)+\op(1),\qquad
 \frac{S_q^{\rm U}}{\sqrt p}
 =\frac1{\sqrt p}\sum_j t_j^q H_q(x_j)+\op(1).
\]

Let $\nu_k=\int_0^1 f(t)^k\,dt/\{\int_0^1 f(t)^2\,dt\}^{k/2}$. For fixed $q$, the weighted Hermite sums $p^{-1/2}\sum_j t_j^qH_d(Z_j)$, $d=2,4,6$, have independent centered normal limits with variances
\[
 \lim_{p\to\infty}\frac{d!}p\sum_{j,k}t_j^q t_k^q\rho_{jk}^d
   =d!\,\nu_{2q}\kappa_d.
\]
For each fixed lag $h\ge0$, $p^{-1}\sum_{j=1}^{p-h}t_j^q t_{j+h}^q\to\nu_{2q}$ by continuity. The lag sum is dominated by a geometric series. In the proof of Lemma~\ref{lem:gauss} take $v=0$ and premultiply $\bm h_d$ and $\mat L_d$ by $\diag(t_j^q)$. The bounded weights preserve $\Var A_{de}=O(p^{-1})$, giving the claimed limits.

For $\soo=\bm 1_n$ and $g(z)=z^q$ or $H_q(z)$, the Poincar\'e bound in the proof of Theorem~\ref{th:joint} gives
\[
 \Var\left[\frac1{\sqrt p}\sum_jt_j^q\{g(Z_j+\delta_j)-g(Z_j)\}\,\bigg|\,\dd\right]
 \le\frac{C_q}p\sum_j(\delta_j^2+|\delta_j|^{2q-2})=o(1).
\]
Since $s\to\infty$, sampling without replacement gives $s^{-1}\sum_{j\in I}t_j^q\conp\nu_q$ with variance $O(1/s)$. By~\eqref{eq:drift} and $\E H_q(Z_j+a)=a^q$, the respective mean--variance pairs of the limiting Gaussian laws are
\[
 (\nu_q\sigma_q h_q,\ \nu_{2q}\sigma_q^2),\qquad
 (\nu_q\eta a_0^{q-2},\ \nu_{2q}q!\kappa_q).
\]
For independent random signs, $\nn{\bar s\dd}_2=\op(1)$ makes both shifts negligible by Cauchy--Schwarz. The bound $|\tau|/4$ in the proof of Theorem~\ref{th:rand} applies to indicators of lower level sets of the weighted polynomials. Thus two sign replicates converge jointly to independent copies of the null limit, giving convergence of the conditional critical values as in Theorem~\ref{th:rand}.

Dividing each Gaussian mean by its standard deviation gives the two standardized drifts since $\nu_q/\sqrt{\nu_{2q}}=\lambda_q$. Theorem~\ref{th:power} gives the result for $S_q$. For nonconstant $f$, Cauchy--Schwarz gives $\lambda_q<1$ and~\eqref{eq:ranking} gives $h_q>0$.
\end{proof}

\prf{Corollary~\ref{co:signmax}}
Write $f_j=1+2(j-1)/(p-1)$ and $u^2=2L-3\ln L+x$ for fixed $x$. The uniform score bound in the proof of Theorem~\ref{th:sign} gives $\max_j|r_D T_j^{\rm S}-f_j(Z_j+\bar s\delta_j)|=\op(L^{-1/2})$ on the signed sample. By Mills' ratio,
\[
 \sum_j2\barF(3u/f_j)\sim p\int_1^3\barF(3u/y)\,dy
 \sim\frac{3p}{u^2}\barF(u)\longrightarrow \frac{3}{4\sqrt\pi}e^{-x/2}.
\]
The Riemann sum error is $O(\barF(u))$. With $y=3(1-z/u^2)$ the tail ratio to $\barF(u)$ tends to $e^{-z}$ and is bounded by $Ce^{-z}$. For the centered Gaussian density $\phi_t$ with covariance $(1-t)\mat I_p+t\mat R$, integrate $\partial_t\phi_t=\sum_{j<k}\rho_{jk}\partial_j\partial_k\phi_t$ over $\prod_j[-3u/f_j,3u/f_j]$ and $0\le t\le1$. Bounding the four boundary terms for each pair by the bivariate marginal densities gives
\[
 \left|\Pp(\max_j f_j|Z_j|\le3u)-\prod_j\{1-2\barF(3u/f_j)\}\right|
 \le C\sum_{j<k}|\rho_{jk}|e^{-u^2/(1+|\rho|)}=o(1).
\]
Hence the limiting distribution function of $(r_D/3)^2S_\infty^{\rm S}-2L+3\ln L$ under the null is $\exp\{-3e^{-x/2}/(4\sqrt\pi)\}$. Since $\nn{\bar s\dd}_\infty=\op(L^{-1/2})$ under sign flips, the same two-replicate argument yields this conditional limit.

Deleting $s$ coordinates leaves the noise limit unchanged. On the original sample,
\[
 \max_{j\in I}\frac{r_D|T_j^{\rm S}|}{\sqrt{2L}}=b\max_{j\in I}f_j+\op(1),
 \qquad \frac{3u}{\sqrt{2L}}\to3 .
\]
For fixed $\epsilon>0$, power conditional on $I$ tends to one if $b\max_{j\in I}f_j>3+\epsilon$ and to $\alpha$ if $b\max_{j\in I}f_j<3-\epsilon$, uniformly over these supports. In random order the $s$ sampled scales converge jointly to independent uniforms on $[1,3]$. Letting $\epsilon\downarrow0$ gives limiting nonrejection probability $(1-\alpha)\{(3/b-1)/2\}^s$. Consistency of $S_\infty$ follows from Theorem~\ref{th:power}.
\end{proof}

\section*{Funding}
Ping Zhao was supported by the Young Scientists Fund of the National Natural Science Foundation of China (Grant No. 12601527). Xiaoxu Zhang was supported by the China Postdoctoral Science Foundation (Grant No. 2025M773116).

Long Feng's research is partially supported by the National Key Research and Development Program of China (Grant Nos.~2019YFC1908502, 2022YFA1003703, 2022YFA1003802, and 2022YFA1003803), Shenzhen Wukong Investment Company, the Tianjin Science Fund for Outstanding Young Scholar (Grant No.~23JCJQJC00150), the Fundamental Research Funds for the Central Universities (Grant Nos.~ZB22000105 and 63233075), the Tianjin Science and Technology Program (Grant No.~24ZXZSSS00320), and the National Natural Science Foundation of China (Grant Nos.~12271271, 12426303, 12231011, 12531011, and 12671323).

\section*{Data and code availability}
The normalized expression profiles are available from NCBI GEO (\href{https://www.ncbi.nlm.nih.gov/geo/query/acc.cgi?acc=GSE48023}{GSE48023} and \href{https://www.ncbi.nlm.nih.gov/geo/query/acc.cgi?acc=GSE48018}{GSE48018}). The \textsf{R} package \texttt{SpatialMedianLq} is available at \mbox{\url{https://github.com/flnankai/SpatialMedianLq}}.

\section*{Declaration of generative AI use}
The authors used ChatGPT (OpenAI) for English-language editing.

\phantomsection

\end{document}